\documentclass[aps,prb,reprint,superscriptaddress,amsmath,amssymb]{revtex4-2}
\usepackage{graphicx}
\usepackage{bm}
\usepackage{booktabs}
\usepackage[dvipsnames]{xcolor}
\usepackage[colorlinks=true,linkcolor=blue!60!black,citecolor=blue!60!black,urlcolor=blue!60!black]{hyperref}

\newcommand{\mc}{\mathcal}
\newcommand{\Ib}{I^{\rm bias}_{\rm max}}
\newcommand{\Ip}{I_{\rm pump}}
\newcommand{\Tbar}{\bar{T}}

\begin{document}

\title{Contact-induced dark states and photon-assisted transport\\ in a driven quasiperiodic Su--Schrieffer--Heeger ring}

\author{Aaitijhya Goswami}
\email{aaitijhyag@iisc.ac.in}
\affiliation{Department of Physics, Indian Institute of Science, Bengaluru, Karnataka 560012, India}

\author{Malay Kumar Bandyopadhyay}
\email{malay@iitbbs.ac.in}
\affiliation{School of Basic Sciences, Indian Institute of Technology, Bhubaneswar, Odisha 752050, India}

\begin{abstract}
When a quantum conductor is coupled to an electrode through a single lead mode that connects coherently to multiple sites, destructive interference can suppress the coupling of selected electronic states to the reservoir. We investigate how periodic driving modifies this contact-induced filtering in a quasiperiodic Su--Schrieffer--Heeger ring with Aubry--Andr\'e--Harper onsite potentials and three-site electrode contacts. Using Floquet nonequilibrium Green's functions, we show that the shared-mode contacts generate an energy-dependent dark-state filter that substantially suppresses the static current. In the uniform-ring limit, the odd states become exact bound states in the continuum, and the bright-state amplitude of the even states varies as $(1+E/t)$, producing an asymmetric antiresonance that persists, in modified form, in the dimerized and quasiperiodic system. Periodic driving partially overcomes this suppression by coupling transport channels at different Floquet energies, allowing weakly coupled states in the bias window to contribute through more strongly coupled channels at shifted energies. For the driving parameters considered, the phase-averaged bias-driven current can increase by factors of about two to two-and-a-half at moderate modulation. This enhancement is strongly dependent on the contact geometry: it is substantially reduced when the electrodes couple through independent channels, and its magnitude also depends on the driving frequency, bias configuration, and electrostatic potential profile. Comparisons with uncorrelated disorder further show that the response cannot be attributed to disorder-induced localization alone. Our results establish a microscopic connection between contact interference and photon-assisted transport, demonstrating that the structure of the electrode coupling can govern how periodic driving restores transport in quasiperiodic quantum conductors.
\end{abstract}

\maketitle
\raggedbottom

\section{Introduction}\label{sec:intro}

The Su--Schrieffer--Heeger (SSH) model~\cite{SSH,SSH80} is a minimal lattice model with nontrivial band topology~\cite{Asboth,RyuHatsugai}, and it has been realized with cold atoms~\cite{Meier}. Its hoppings $t_1$ and $t_2$ alternate along the chain, and dimerization opens a gap of width $2|t_2-t_1|$ at the band center. Quasiperiodic modulation competes with the dimerization. In the Aubry--Andr\'e--Harper (AAH) model~\cite{Harper,AubryAndre} the onsite energies follow an incommensurate cosine of strength $W$. The spectrum fragments as $W$ grows, and in one dimension every state localizes beyond a critical value. This transition has been observed with cold atoms and in photonic lattices~\cite{Roati,Lahini}, and transport through an AAH chain coupled to reservoirs is anomalous at the critical point~\cite{Purkayastha}.

Rings that combine dimerized hopping with quasiperiodic or aperiodic site energies have been studied for flux-driven persistent currents~\cite{RoySciRep,RoySciPost,RoyChinJP,RoyPRB} and, between two electrodes, for bias-driven circular currents~\cite{MondalEPL}. Dimerized rings and chains with such site energies have also been studied for thermoelectric conversion~\cite{BhattPhysE,BhattJAP}, and Aharonov--Bohm interferometers~\cite{AharonovBohm,Gefen}, including ones built from quantum dots, have been analyzed as quantum heat engines~\cite{BedkihalRev,SridharAB}. Sridhar, Roy and Bandyopadhyay~\cite{Sridhar} studied an SSH ring with AAH onsite energies whose electrodes each couple to several ring sites. Multisite coupling moves the transport optimum away from $t_1=t_2$, but the current collapses as the modulation grows~\cite{Sridhar,SridharTE}.

Periodic driving offers a way to restore transport. A sinusoidal field renormalizes hopping amplitudes and can switch them off entirely, which is the origin of dynamic localization~\cite{Dunlap}. More generally, periodic driving can reshape band structures~\cite{Grifoni,Eckardt,Oka} and can make a trivial system topological~\cite{Kitagawa,Lindner}. In an open conductor the drive also opens inelastic channels in which electrons absorb or emit quanta $\hbar\omega$~\cite{TienGordon,Platero}, and it can pump a dc current with no bias at all~\cite{Kohler}. In disordered chains, ac fields can control the localization length~\cite{HolthausPRL}, and in an isolated Anderson chain a uniform field at frequencies below the bandwidth increases it~\cite{MartinezMolina}. In closed quasiperiodic chains with staggered hopping, a hopping drive produces mobility gaps and multifractal Floquet states~\cite{Aditya}, a driven generalized AAH chain develops Floquet mobility edges~\cite{DasGPD}, and cold-atom experiments on a driven quasiperiodic chain have mapped metallic and localized regions that depend on both the drive and the quasidisorder~\cite{Dotti}. Light-irradiated AAH chains and ladders~\cite{Sarkar}, a six-site molecular ring between two electrodes~\cite{GangulyWire} and extended SSH chains~\cite{Singha} have been treated with the frequency far above the bandwidth, where only Bessel-renormalized hoppings remain and the two-terminal transmission is a static problem. SSH chains driven by an ac field and contacted at their ends show topological signatures in their current and shot noise~\cite{Niklas}, the photon-assisted transmission of driven dimer arrays reflects their chiral symmetry~\cite{Balabanov}, and driving a single site of a clean chain produces Fano resonances and Floquet bound states~\cite{Thuberg,Agarwala}. In rings between two leads, a harmonically varying flux can pump current~\cite{ShinHong,Ludovico}, a single driven parameter pumps when a static flux is also applied~\cite{FoaTorres}, and microwave-driven rings of four quantum dots have been studied for thermoelectric conversion~\cite{Senapati}.

A contact that couples one lead mode to several sites is itself an interferometer, and the state combinations it cannot see are well known in mesoscopic transport. In a double quantum dot attached in parallel to two leads, the antibonding state decouples completely when the geometry is symmetric, and its Fano resonance collapses into a ``ghost'' resonance~\cite{LadronDG2003}. Such decoupled states are bound states in the continuum (BICs). They appear in parallel-coupled triple dots~\cite{LadronDG2006} and in open Aharonov--Bohm rings~\cite{BulgakovABring}, and an ac side gate can create them in a ring between two leads~\cite{GonzalezSantander}. In coupled dots, a superposition that decouples from a lead is a dark state, the electronic analog of coherent population trapping~\cite{Brandes,Michaelis}. Dark states block transport in triple dots~\cite{Emary} and are created or destroyed by local ac gates~\cite{GallegoMarcos}. In molecular electronics, destructive interference between the paths around a ring~\cite{Cardamone} and between several anchoring points~\cite{Lambert} controls the conductance, and the contacts decide how much of it survives~\cite{KeYangBaranger}. Photon-assisted tunneling through an ac potential step~\cite{TienGordon,Platero} and sideband-assisted propagation in disordered chains~\cite{MartinezMolina} are likewise established.

Previous studies of quasiperiodic SSH rings with multisite electrode coupling have established that the contact geometry can strongly modify transport and shift its optimum away from the uniform-chain limit~\cite{Sridhar,SridharTE}. However, the microscopic role of interference at the contacts in suppressing transport, and the extent to which periodic driving can overcome this suppression, have remained insufficiently understood. Here, we identify a dark-contact filter arising from the rank-one coupling of each electrode to three ring sites through a single lead mode. In the uniform ring it turns the odd states into exact bound states in the continuum and the even states into quasi-bound states whose coupling vanishes at a fixed energy below the band center. We derive its energy dependence analytically in the uniform-ring limit and show how dimerization and quasiperiodic modulation modify the resulting antiresonance. Within a Floquet nonequilibrium Green's-function framework, we then establish how photon-assisted channels bypass this filter by coupling weakly transmitting states in the transport window to more strongly coupled states in energetically shifted Floquet replicas. By comparing shared-mode and independent-channel contacts, quasiperiodic and uncorrelated potentials, and global and local drives, we isolate the conditions under which this enhancement occurs and distinguish it from changes in the effective static Hamiltonian or localization properties. Our results thus provide a microscopic account of how contact interference and Floquet sidebands cooperate to control transport in driven quasiperiodic quantum rings.

We use two global drives and a local one, chosen as distinct tests. An onsite ac field along the source--drain axis varies slowly inside the ring and acts mainly as an ac potential step between the contact sites and the electrodes. An antiphase modulation of the two hoppings acts uniformly in the bulk and modulates the dimerization. Driving a single site tests whether a local drive at a contact is enough. An ac flux through the ring is treated in Appendix~\ref{app:flux}.

Our results fall into three parts. (A) Averaged over the phase of the quasiperiodic potential, the drives roughly double the bias-driven current at moderate modulation and make it less sensitive to the configuration. The gain needs electrodes that couple to several sites through one lead mode, and for the field and hopping drives a quasiperiodic rather than random potential, partly through its correlated energies on the contact sites. (B) The extra current comes from photon-assisted transmission from nearly dark states in the bias window to bright states up the sideband ladder. At $\omega=2$ one-photon processes dominate. At lower frequency multiphoton processes reach the bright states as well, and the gain grows. Where the window states are localized, the same processes give access to extended states. (C) With forward bias, a drive on one contact site is as effective as the field on the whole ring, because the resulting photon-assisted injection reaches bright states. We bracket the results by the contact model, the lead bandwidth and the electrostatics, using a Floquet nonequilibrium Green's function (NEGF) method that reduces exactly to the static one of Ref.~\cite{Sridhar}.

Section~\ref{sec:model} introduces the model, Sec.~\ref{sec:formalism} the formalism and Sec.~\ref{sec:dark} the dark contact states of the static ring. Sections~\ref{sec:gains}--\ref{sec:contactdrive} present results (A)--(C), Sec.~\ref{sec:experiment} discusses realizations and Sec.~\ref{sec:conclusions} summarizes. The appendices collect numerical checks, the high-frequency limit, the electrostatic and lead brackets, ring size and lead coupling, the ac flux, the optimal dimerization and topology, the Floquet states of the isolated ring, the elastic and inelastic currents and the pumped current, and single-configuration maps.

\section{Model}\label{sec:model}

\subsection{Quasiperiodic SSH ring}

\begin{figure}[tb]
\centering
\includegraphics[width=\columnwidth]{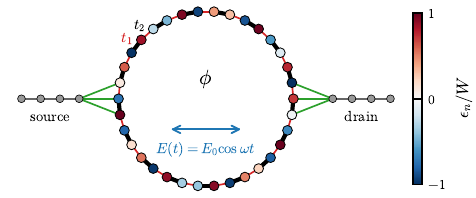}
\caption{Quasiperiodic SSH ring with $N=34$ sites, coupled to each electrode through three sites. Thin red and thick black bonds are the hoppings $t_1$ and $t_2$, and the color of each site gives its AAH onsite energy. The field of drive (a) points along the source--drain axis.}
\label{fig:ring}
\end{figure}

The system (Fig.~\ref{fig:ring}) is a ring of $N$ sites coupled to a source ($S$) and a drain ($D$) electrode, $H(t)=H_R(t)+H_S+H_D+H_{SR}+H_{DR}$. Without a drive the ring Hamiltonian is~\cite{Sridhar}
\begin{equation}
\begin{split}
H_R^{(0)}={}&\sum_{n=1}^{N}\epsilon_n c_n^\dagger c_n\\
&+\sum_{n=1}^{N/2}\Big[t_1e^{i\theta}c_{2n-1}^\dagger c_{2n}+t_2e^{i\theta}c_{2n}^\dagger c_{2n+1}+{\rm H.c.}\Big],
\end{split}
\label{eq:HR}
\end{equation}
with $c_{N+1}\equiv c_1$. A static flux $\phi$ enters through the Peierls phase~\cite{Peierls} $\theta=2\pi\phi/(N\phi_0)$, with $\phi_0=h/e$; we take $\phi=0$. We measure the dimerization by $\alpha=t_1/t_2$. The onsite energies are
\begin{equation}
\epsilon_n=W\cos(2\pi bn+\phi_{\rm AAH}),\qquad b=\frac{\sqrt5-1}{2}.
\end{equation}
We take $N=34$ and $t_2=1$ as the energy unit. Since $Nb=21.01$, the potential of the $34$-site ring is essentially that of the $21/34$ rational approximant; ``quasiperiodic'' refers to the incommensurate parent potential, and the phase average of Sec.~\ref{sec:phaseconv} samples it.

\subsection{Electrodes and contacts}\label{sec:leads}

The electrodes are semi-infinite tight-binding chains, and every site in the source set $\mc S$ couples with strength $\tau$ to the terminal site of the source, and likewise for the drain set $\mc D$~\cite{Sridhar},
\begin{equation}
\begin{gathered}
H_\ell=t_0\sum_{m\ge1}\big(a^\dagger_{\ell,m}a_{\ell,m+1}+{\rm H.c.}\big),\\
H_{\ell R}=\tau\sum_{p\in\ell}\big(a^\dagger_{\ell,1}c_p+{\rm H.c.}\big),\qquad \ell\in\{S,D\}.
\end{gathered}
\label{eq:leads}
\end{equation}
Integrating out electrode $\ell$ gives the self-energy $\Sigma_\ell(E)=\tau^2g(E)\,v^\ell v^{\ell T}$, where $v^\ell$ is the indicator vector of the contact set and $g(E)=[E-i\sqrt{4t_0^2-E^2}]/(2t_0^2)$ is the surface Green's function of the chain inside its band $|E|<2t_0$. Like Ref.~\cite{Sridhar} we work in the wide-band limit $t_0\to\infty$ at fixed $\gamma=2\pi\tau^2\rho_0=2\tau^2/t_0$, with $\rho_0=1/(\pi t_0)$ the surface density of states at the band center~\cite{Datta,Kohler}. The hybridization matrices are then energy independent and rank one,
\begin{equation}
(\Gamma_\ell)_{pp'}=\gamma\,v^\ell_p v^\ell_{p'}.
\label{eq:Gamma}
\end{equation}
We use $\gamma=0.05$ and the symmetric three-site contacts $\mc S=\{N,1,2\}$, $\mc D=\{N/2,N/2+1,N/2+2\}$. Because all contact sites of an electrode couple to one lead site, the electrode couples to a ring state $\psi$ only through the bright combination $v^{\ell T}\psi$ of its contact amplitudes; the two orthogonal, dark combinations do not couple at all (Sec.~\ref{sec:dark}). Which states are bright depends on the sign convention. With $t_{1,2}>0$ and equal couplings, the bright combination is largest at the top of the band. For $t<0$, or equivalently couplings $(1,-1,1)$ after the gauge transformation $c_n\to(-1)^nc_n$, the spectrum of bright weights is mirrored, $E\to-E$, and every statement below about polarity, sideband sign or the preferred contact is reversed; phase-averaged gains of the global drives are unchanged (Sec.~\ref{sec:static}).

To separate the role of this shared lead mode we compare with other contact models: unequal amplitudes $v^\ell=(1,x,1)$ on the three contact sites, normalized to the same $|v^\ell|^2$; independent channels, $(\Gamma_\ell)_{pp'}=\gamma\,\delta_{pp'}$ for $p\in\ell$; a single contact site of coupling $3\gamma$, which has the same total coupling; and the interpolation $\Gamma_\ell=\gamma[c\,v^\ell v^{\ell T}+(1-c)\,{\rm diag}(v^\ell)]$. We also test finite lead bandwidth, Eq.~\eqref{eq:leads} with finite $t_0$, and a narrow-band contact in which the contact sites couple to a reservoir dot of width $\Gamma_d$, $\Sigma_\ell(E)=\tfrac14\gamma\Gamma_d\,v^\ell v^{\ell T}/(E+\tfrac{i}{2}\Gamma_d)$, normalized so that $\Gamma_\ell(0)$ is unchanged.

\subsection{Periodic drives}\label{sec:drives}

We use two global drives and a single-site drive of frequency $\omega$.

\textit{(a) Onsite field drive.} An ac field along the source--drain axis acts on the ring sites, which sit at angles $\varphi_n=2\pi(n-1)/N$ measured from the source,
\begin{equation}
\epsilon_n\to\epsilon_n+A\cos\varphi_n\cos\omega t.
\label{eq:field}
\end{equation}
Here $A=eE_0R$ is the potential drop from the center of a ring of radius $R$ to its rim. The electrodes are held at fixed potential, so the contact sites, where $\cos\varphi_n\approx\pm1$, oscillate against them. After the gauge transformation of Appendix~\ref{app:hf}, these ac potential steps become phase-modulated couplings to the electrodes, and keeping only them gives the Tien--Gordon problem of a static ring between ac-modulated electrodes~\cite{TienGordon,Platero}. The rest of the drive becomes phase-modulated hoppings inside the ring, with Bessel argument at most $2A\sin(\pi/N)/\omega\approx0.09$ per bond for $A=1$, $\omega=2$. Keeping only this part is equivalent to letting each electrode oscillate together with its contact sites. Whether real electrodes follow the field is a question of electrostatics, which we bracket in Appendix~\ref{app:brackets}.

\textit{(b) Staggered hopping drive.} The two hoppings are modulated in antiphase,
\begin{equation}
t_1\to t_1+\delta\cos\omega t,\qquad t_2\to t_2-\delta\cos\omega t.
\label{eq:hop}
\end{equation}
As a control we also use an in-phase modulation, $t_{1,2}\to t_{1,2}(1+\eta\cos\omega t)$, which keeps $\alpha$ fixed.

\textit{(c) Single-site drive.} To find out which sites matter for drive (a), we also drive a single site $j$, $\epsilon_j\to\epsilon_j+A\cos\omega t$.

The drives differ in strength. As a practical measure of the drive strength, we use the norm of the first-harmonic Hamiltonian divided by $\sqrt N$, $s=\|H_{\pm1}\|/\sqrt N$, which is $A/2\sqrt2=0.35$ for the field drive at $A=1$ and $\delta/\sqrt2=0.21$ for the hopping drive at $\delta=0.3$. For onsite drives $s$ is not gauge invariant: inside the ring most of the field drive can be removed by a gauge transformation, and what remains is bond phases of at most $2A\sin(\pi/N)/\omega\approx0.09$ and the ac step at the contacts. Section~\ref{sec:freq} compares the drives at equal $s$.

\section{Floquet nonequilibrium Green's functions}\label{sec:formalism}

\subsection{Floquet Green's function}\label{sec:dyson}

We use the conventions of Ref.~\cite{Sridhar}, in which the retarded self-energy in the wide-band limit is $\Sigma^r=-\tfrac{i}{2}(\Gamma_S+\Gamma_D)$ and the static Green's function is
\begin{equation}
G^{r}(E)=\Big[E-H_R^{(0)}+\frac{i}{2}(\Gamma_S+\Gamma_D)\Big]^{-1},
\label{eq:Gstatic}
\end{equation}
with static transmission $T(E)={\rm Tr}[\Gamma_S G^r\Gamma_D G^a]$~\cite{Sridhar,Datta,DattaQT}. With the drive on we write $H_R(t)=\sum_mH_me^{-im\omega t}$ and expand the two-time Green's function as $G^r(t,t')=\sum_k\int\frac{dE}{2\pi}e^{-i(E+k\omega)t}\mc G_{k0}(E)e^{iEt'}$, where $\mc G_{k0}(E)$ takes an electron injected at energy $E$ into the sideband at $E+k\omega$~\cite{Shirley,Sambe,Kohler}. The Dyson equation in Sambe space gives
\begin{equation}
\begin{gathered}
\mc G(E)=\big[E-\mc M\big]^{-1},\\
\mc M_{mn}=H_{m-n}-m\omega\,\delta_{mn}+\Sigma^r(E+m\omega)\,\delta_{mn},
\end{gathered}
\label{eq:GF}
\end{equation}
with replicas $m=-K,\dots,K$. The electrodes are undriven, so the self-energy is diagonal in the replica index; in the wide-band limit it is the same in every replica, and each diagonal block of $E-\mc M$ is the inverse static Green's function~\eqref{eq:Gstatic} at energy $E+m\omega$. Without a drive, $\mc G_{00}=G^r$ and $\mc G_{k0}=0$ for $k\neq0$.

\subsection{Transmission and current}\label{sec:transmission}

The probability that an electron entering from electrode $\ell$ at energy $E$ leaves through $\ell'$ after absorbing ($k>0$) or emitting ($k<0$) $|k|$ quanta is~\cite{Kohler}
\begin{equation}
T^{(k)}_{\ell'\ell}(E)={\rm Tr}\big[\Gamma_{\ell'}(E+k\omega)\,\mc G_{k0}(E)\,\Gamma_\ell(E)\,\mc G^\dagger_{k0}(E)\big],
\label{eq:Tk}
\end{equation}
and $\Tbar(E)=\sum_kT^{(k)}_{DS}(E)$. The time-averaged current into the drain is, in units of $e/h$,~\cite{Kohler}
\begin{equation}
\begin{gathered}
I=\sum_kI_k,\\
I_k=\int dE\,\Big[T^{(k)}_{DS}(E)f_S(E)-T^{(k)}_{SD}(E)f_D(E)\Big],
\end{gathered}
\label{eq:current}
\end{equation}
where $f_{S,D}$ are Fermi functions with chemical potentials $\mu_{S,D}=\mp V/2$ and temperature $\Theta=0.05$ (in units of $t_2/k_B$). We call this polarity, $\mu_S<\mu_D$, forward bias: electrons flow from the drain to the source, so the electric current flows from the source to the drain. Reversed bias, $\mu_S>\mu_D$, puts the source contact at the higher chemical potential. In the static limit Eq.~\eqref{eq:current} is the Landauer formula~\cite{Landauer,Buttiker,Imry}. We keep the electrode labels of Ref.~\cite{Sridhar}, so the source is the electrode at the lower chemical potential and electrons flow from the drain into the source. In electron language, raising $V$ empties source states with $-V/2<E<0$ and fills drain states with $0<E<V/2$; the bias-driven current is carried by drain electrons that reach these empty source states, directly or after absorbing or emitting quanta. We checked both polarities for the phase-averaged results at $V=2$; Table~\ref{tab:main} gives the reversed-bias gains, and the text notes where reversal matters. Unlike Ref.~\cite{Sridhar} we set the thermal bias to zero; with the small thermal bias used there the gains change by at most $2.3\%$.

With a drive, current flows even at $V=0$. We distinguish the bias-driven and the pumped currents,
\begin{equation}
\Ib=\big|I(V=2)-I(0)\big|,\qquad \Ip=I(V=0),
\label{eq:Ib}
\end{equation}
at the largest bias of Ref.~\cite{Sridhar}. In every configuration of the main ensemble, $|I(V)-I(0)|$ evaluated at eleven biases $0<V\le2$ is largest at $V=2$, so $\Ib$ is also its maximum over this range. No drive reverses the sign of the bias-driven current relative to the static ring at any of the $4032$ configurations of the main ensemble, nor in any of the controls in which the Hamiltonian does not depend on the bias (the exceptions are discussed in Appendix~\ref{app:brackets}), so $\Ib$ measures the magnitude of a current with the static direction. At $V=2$ we split the bias-driven current into an elastic part $I_{\rm el}=I_0(2)-I_0(0)$ and an inelastic part $I_{\rm inel}=\sum_{k\neq0}[I_k(2)-I_k(0)]$; the integrand of $I_k(2)-I_k(0)$ is the energy-resolved contribution $j_k(E)$. This split is defined by the form of Eq.~\eqref{eq:current} and is not unique: eliminating the reflection terms with the outgoing instead of the incoming unitarity relation redistributes current among the $I_k$ without changing their sum. Section~\ref{sec:eres} compares it with a net-exchange form.

For the field drive we use two references. In the Tien--Gordon reference the ring is static and electrode $\ell$ oscillates as $-U_\ell\cos\omega t$ against its contact sites, where $U_\ell=A\langle\cos\varphi_p\rangle_{p\in\ell}\approx\pm0.99A$. In the interior reference the field drive acts on the ring and electrode $\ell$ oscillates as $\lambda U_\ell\cos\omega t$ with $\lambda=1$; intermediate $\lambda$ describes electrodes that partly follow the field. In the wide-band limit an oscillating electrode leaves $\Sigma^r$ unchanged, and an electron from $\ell$ at reservoir energy $E$ enters replica $n$ coherently with amplitude $J_n(\lambda U_\ell/\omega)$.

\subsection{Numerics}\label{sec:numerics}

We diagonalize the wide-band $\mc M=P\Lambda P^{-1}$ once per parameter set and evaluate each amplitude $v_{\ell'}^T\mc G_{k0}(E)v_\ell$ as a sum over poles on the whole energy grid, with spacing $5\times10^{-4}$. Energy-dependent self-energies, other contact models and coherent injection are added as a low-rank correction. With $U$ the contact vectors of all replicas and $X=U^T\mc G_{\rm WB}U$, the contact block of the Green's function is $U^T\mc GU=X(1-\Delta X)^{-1}$, where $\Delta$ holds the difference between the actual and the wide-band self-energy for each channel and replica. The pole matrix $P$ is well conditioned; over a random sample of $120$ driven configurations its condition number is at most $9.5$, and the pole expansion agrees with direct LU solution (Appendix~\ref{app:checks}).

Unless stated otherwise $\omega=2$, below but comparable to the bandwidth $2(t_1+t_2)$ of the clean ring; Sec.~\ref{sec:freq} varies it. All ensemble results use one grid, $14$ values $0.05\le\alpha\le2$ and $W=0,0.25,\dots,2$. The main results average over $32$ equally spaced AAH phases, and the controls over $8$; uncertainties are $95\%$ bootstrap intervals over phases. We call $0.5\le W\le1.5$ moderate and $W>1.5$ strong modulation, and average over $\alpha<1$, the dimerized side favored by multisite coupling~\cite{Sridhar}. Single-configuration maps at $\phi_{\rm AAH}=0$ are given in Appendix~\ref{app:single}. With these parameters the static maximum current is $0.093$ at $\alpha\approx0.2$, $W=0$; with the thermal bias of Ref.~\cite{Sridhar} it is $0.092$, the value found there. We regard this as a consistency check of the static limit only.

\section{Dark contact states}\label{sec:dark}

\subsection{Uniform ring}

The contact filter can be worked out exactly for the clean uniform ring ($\alpha=1$, $W=0$). The reflection $n\to2-n$ through sites $1$ and $N/2+1$ maps each contact set onto itself, so the eigenstates at $E=2t\cos k$ can be chosen even, $\psi_n\propto\cos k(n-1)$, or odd, $\psi_n\propto\sin k(n-1)$. Odd states vanish on the central contact site and have opposite amplitudes on the two outer ones, so they are exactly dark at both contacts. For even states the bright amplitude at the source is $\psi_N+\psi_1+\psi_2\propto1+2\cos k=1+E/t$. Summed over the degenerate pair, the fraction of the contact weight that is bright is
\begin{equation}
f_{\rm b}(E)=\frac{|v^{T}\psi|^2/3}{\sum_{p}|\psi_p|^2}=\frac{(1+E/t)^2}{9},
\label{eq:bright}
\end{equation}
and the same holds at the drain. A random vector has $f_{\rm b}=1/3$. The bright fraction vanishes at $E=-t$, the lower edge of the bias window at $V=2$, is $1/9$ at the band center, and rises to $1$ at the upper band edge $E=2t$. The filter is therefore strongly particle--hole asymmetric. States in the lower part of the window are nearly dark, while states one quantum above the window, near $E\approx1$--$2$, are bright. A drive that moves electrons up by $\omega=2$ moves them from dark into bright states.

\subsection{Dimerization and modulation}

\begin{figure}[tb]
\centering
\includegraphics[width=\columnwidth]{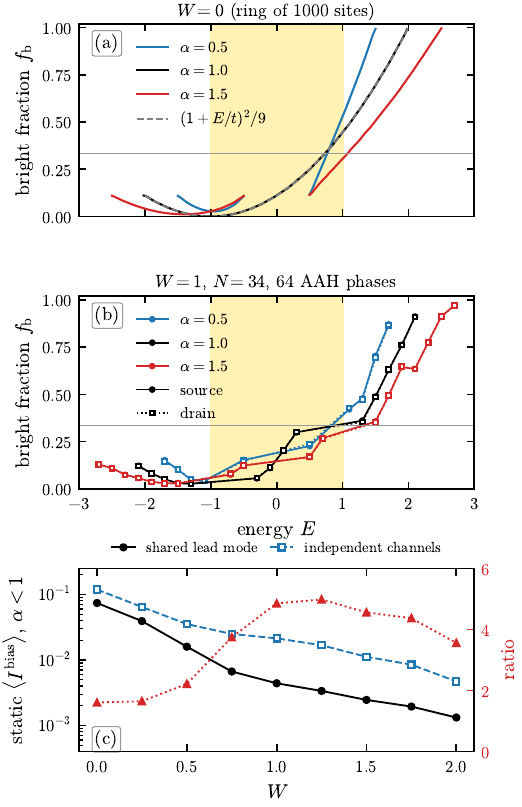}
\caption{Bright fraction $f_{\rm b}$ of the contact weight, Eq.~\eqref{eq:bright}, against energy. (a) Clean rings ($W=0$, $1000$ sites) for $\alpha=0.5$, $1$ and $1.5$, with the analytic result for $\alpha=1$ (dashed). (b) $N=34$, $W=1$, at the source (filled) and the drain (open). In each energy bin of width $0.2$, $f_{\rm b}$ is the ratio of the summed bright weight to the summed contact weight of the eigenstates of $64$ AAH phases; the finer phase sampling only fills the bins. Shading: bias window at $V=2$; gray line: $f_{\rm b}=1/3$. (c) Static $\Ib$ averaged over $32$ phases and $\alpha<1$ for the shared lead mode and for independent channels at each contact site, and their ratio (right axis).}
\label{fig:bright}
\end{figure}

Figure~\ref{fig:bright} shows how the dimerization and the AAH potential change this picture. In the clean SSH ring [Fig.~\ref{fig:bright}(a)] the zero becomes a shallow nonzero minimum that moves with $\alpha$, from $f_{\rm b}\approx0.03$ at $E\approx-0.96$ for $\alpha=0.5$ to $f_{\rm b}\approx0.01$ at $E\approx-1.4$ for $\alpha=1.5$, where it is very flat between $E\approx-1.6$ and $-1.2$. The bright fraction stays below about $0.15$ on the lower side of the window and rises steeply above $E\approx0.5$. At $W=1$ [Fig.~\ref{fig:bright}(b)] the antiresonance broadens and partly fills in, with minima of $0.03$--$0.05$ near $E\approx-1.3$, but the asymmetry survives. States in the window carry $13$--$23\%$ of their contact weight in the bright combination (averaged over phases, for $0.5\le\alpha\le1.5$ and $W\le1.5$), against $37$--$47\%$ for states with $|E|>1$, and the source and drain curves nearly coincide. Individual configurations can be much darker. For $\phi_{\rm AAH}=0$ at the points of Fig.~\ref{fig:eres} below, the window states put less than $0.5\%$ of their drain contact weight in the bright combination.

\subsection{Consequences for static transport}\label{sec:static}

The filter suppresses the static current wherever the window is dominated by nearly dark states, and Fig.~\ref{fig:bright}(c) shows how much. With independent channels at each contact site the dark combinations couple too. Averaged over $32$ phases and $\alpha<1$, independent channels raise the static current by a factor of $1.6$ in the clean ring and by $4.9$--$5.0$ at $W=1$--$1.25$. Between $W=0$ and $W=1$ the current with the shared lead mode falls $17$-fold, against $5.6$-fold with independent channels. On a logarithmic scale the filter therefore accounts for about $40\%$ of the suppression at moderate modulation, and the rest comes from the ring.

Localization is the other cause. To decide which states are localized we computed the inverse participation ratio ${\rm IPR}=\sum_n|\psi_n|^4$ of the window states of open chains of $610$ and $1597$ sites, averaged over four AAH phases, and its scaling exponent $D_2=-d\ln{\rm IPR}/d\ln L$. The exponent is close to either $0$ (localized) or $1$ (extended) on the whole grid. Localized window states occur for $\alpha\le0.2$ at $W=0.5$, $\alpha\le0.5$ at $W=1$, $\alpha\le0.8$ at $W=1.5$, and nearly all $\alpha$ for $W\ge1.75$. For example, at $\alpha=0.5$, $W=1$ the window states have ${\rm IPR}\approx0.22$ at every length from $233$ to $1597$ sites, while the states one quantum above them scale as $1/L$. At the points of Fig.~\ref{fig:eres}, $(\alpha,W)=(0.8,1.23)$ and $(0.875,1.46)$, both the window states and those one quantum away scale as $1/L$ (${\rm IPR}=0.022\to0.0034$ between $233$ and $1597$ sites), so they are extended. There the low current is not localization but the contact filter: with independent channels the static current at these two points is $0.094$ and $0.095$ instead of $0.0022$ and $0.0026$, and no drive changes them by more than $4\%$. At $(\alpha,W)=(0.5,1)$, where the window states are localized, independent channels raise the static current only from $0.0017$ to $0.011$, and with independent channels the field and hopping drives still raise it from $0.011$ to $0.030$ and $0.032$. The size dependence points the same way. At moderate modulation the $68$-site ring conducts better than the $34$-site ring, which would not happen if transport there were limited by localization; at strong modulation, where most window states are localized, it conducts worse (Appendix~\ref{app:robust}).

\section{Recovery of transport}\label{sec:gains}

\subsection{Shared lead mode}\label{sec:shared}

\begin{figure*}[tbp]
\centering
\includegraphics[width=\textwidth]{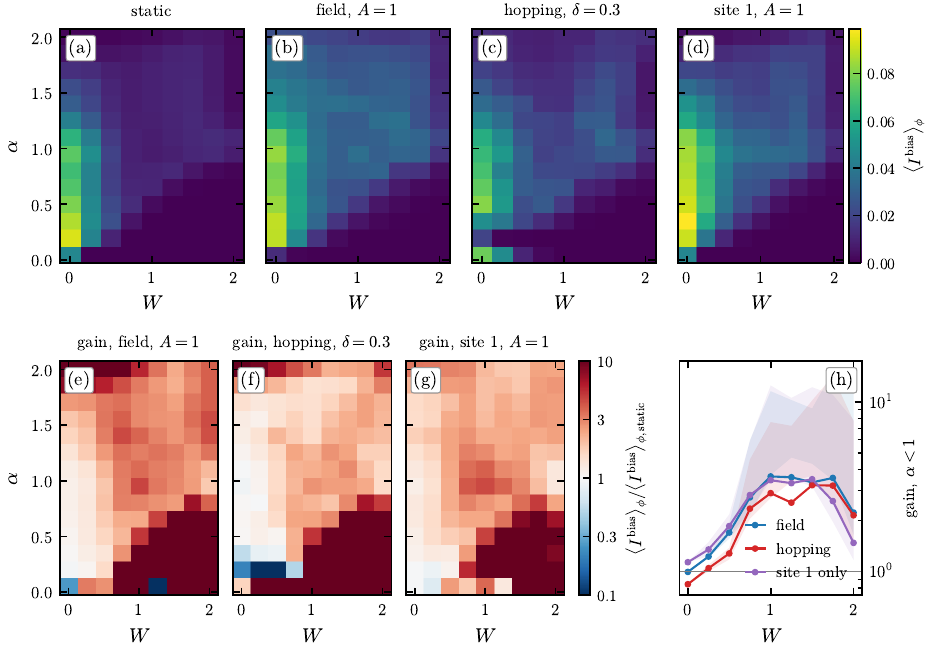}
\caption{Results averaged over $32$ AAH phases ($\omega=2$; $A=1$, $\delta=0.3$; three-site contacts sharing one lead mode). (a)--(d) Phase-averaged $\Ib$ for the static ring, the field drive, the hopping drive and a drive on site $1$ alone. (e)--(g) Gain, the ratio of the phase-averaged driven and static currents, on a logarithmic color scale. (h) Gain averaged over $\alpha<1$ against $W$. Bands: interquartile range over the $32$ phases of the gain of each phase.}
\label{fig:phaseavg}
\end{figure*}

\begin{table*}[tbp]
\caption{Gains of the bias-driven current for three-site contacts sharing one lead mode ($N=34$, $\omega=2$; $A=1$, $\delta=0.3$; $32$ AAH phases). Moderate: $0.5\le W\le1.5$; strong: $W>1.5$. Ratio: driven $\Ib$ averaged over phases and over $\alpha<1$, divided by the static $\Ib$ averaged in the same way; brackets: bootstrap interval over phases. The phases are correlated translates of one potential, so the intervals are indicative. Reversed: the same ratio with $\mu_{S,D}=\pm V/2$. Median of the per-configuration gains $g$ at each $(\alpha,W,\phi_{\rm AAH})$, and their typical value $\exp\langle\ln g\rangle$ for $0.5\le\alpha<1$ only, since for $\alpha\le0.35$ both currents are often tiny and dominate the logarithmic average (Sec.~\ref{sec:shared}); $>1$: percentage of configurations with $g>1$. Inelastic: share of $I_{\rm inel}$ in $\Ib$. First row: static $\Ib$.}
\label{tab:main}
\centering\small\setlength{\tabcolsep}{4pt}
\begin{tabular}{lcccccccc}
\toprule
& \multicolumn{6}{c}{moderate, $\alpha<1$} & moderate & strong\\
\cmidrule(lr){2-7}
& ratio & reversed & median & typical &  $>1$ (\%) & inel.\ (\%) & $\alpha>1$ & $\alpha<1$\\
\midrule
static & $0.0066$ & & & & & & $0.0086$ & $0.0016$\\
field & $2.49$ $[2.11,2.99]$ & $2.49$ & $7.4$ & $5.6$ & $98$ & $68$ & $3.30$ & $3.02$ $[2.2,4.8]$\\
hopping & $1.99$ $[1.74,2.31]$ & $1.98$ & $5.2$ & $4.3$ & $89$ & $42$ & $2.03$ & $2.78$ $[2.0,4.3]$\\
site $1$ & $2.54$ $[2.07,3.12]$ & $1.93$ & $4.2$ & $4.8$ & $92$ & $80$ & $2.50$ & $2.15$ $[1.5,3.4]$\\
\bottomrule
\end{tabular}
\end{table*}

Figure~\ref{fig:phaseavg} and Table~\ref{tab:main} summarize the gains for three-site contacts sharing one lead mode. Our main measure is the ratio of averages: the driven $\Ib$, averaged over phases and over $\alpha<1$ in a range of $W$, divided by the static $\Ib$ averaged in the same way. It is dominated by the configurations that conduct best and is the conservative measure. At moderate modulation it is $2.0$--$2.5$ for all three drives, and the drives raise the current in $89$--$98\%$ of the configurations. The distribution of per-configuration gains is broad and skewed, with medians of $4$--$7$. The logarithmic mean is not a useful measure over the whole range. In $28\%$ of the configurations the static current is below $10^{-5}$. These rings are not gapped, since each has $8$--$12$ eigenvalues in the bias window, but $96\%$ of them have $\alpha\le0.35$, where the ring nearly splits into $t_2$ dimers and the window states are strongly localized. At $\alpha=0.05$, $76\%$ of the static and $61\%$ of the field-driven currents are below $10^{-8}$, beyond what our energy grid resolves, while the hopping drive, which modulates the weak bond $t_1$, raises the median current to about $10^{-4}$. Ratios of such currents dominate $\langle\ln g\rangle$. For $0.5\le\alpha<1$ the typical gains are $5.6$ (field), $4.3$ (hopping) and $4.8$ (site $1$), close to the medians over the same range, $4.9$, $3.8$ and $3.9$. Reversing the bias leaves the gains of the global drives unchanged to within $1\%$, and lowers that of the site-$1$ drive from $2.5$ to $1.9$ (Sec.~\ref{sec:contactdrive}). At strong modulation the intervals are wide, and we draw no conclusions from them.

The drives raise the current where the static ring conducts poorly. They change the current of the clean ring by between $-16\%$ and $+13\%$, and their gains grow with $W$ to $2.9$--$3.6$ at $W=1$ [Fig.~\ref{fig:phaseavg}(h)]. The size of the gain is not universal. For rings of $10$ to $144$ sites it ranges from $1.0$ to $3.9$, and it is largest where the static current is smallest (Appendix~\ref{app:robust}). We therefore regard the numbers for $N=34$ as an example of the mechanism rather than as a prediction for other sizes.

\subsection{Phase averaging}\label{sec:phaseconv}

\begin{figure*}[tbp]
\centering
\includegraphics[width=\textwidth]{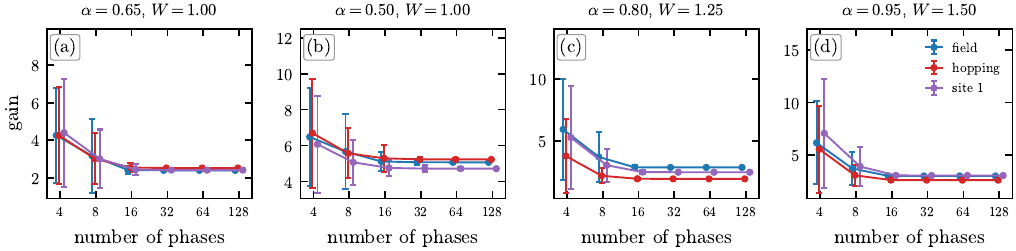}
\caption{Convergence of the phase average. Gain at four points against the number $M$ of equally spaced AAH phases ($\omega=2$; $A=1$, $\delta=0.3$; shared lead mode). Symbols: mean over the $128/M$ sets of phases; bars: their standard deviation. Symbols are offset horizontally for clarity.}
\label{fig:conv}
\end{figure*}

In a finite ring the static current depends strongly on $\phi_{\rm AAH}$, since it is carried by a few narrow resonances. At moderate modulation its coefficient of variation between phases has a median of $1.2$ over the grid points, against $0.36$--$0.75$ for the driven currents, so the drives make transport less sensitive to the configuration. Figure~\ref{fig:conv} tests the convergence of the gain itself at four points with $128$ phases. With eight phases the gain at a single point scatters by $27$--$82\%$ of its converged value and is biased upward, because a ratio of averages over few phases is dominated by whichever phases contain a strong static resonance. With $16$ phases the scatter falls to $4$--$15\%$, and with $32$ phases the mean agrees with the $128$-phase value to $0.1\%$. Our main results therefore use $32$ phases. The controls use eight phases, each compared with the shared-mode ring on the same phases. This subset sits on the low side: its static current is higher ($0.0087$ against $0.0066$) and its shared-mode gains are lower ($2.1$, $1.9$ and $2.1$ against $2.5$, $2.0$ and $2.5$). Comparisons on the same phases are unaffected, and absolute gains from the controls are conservative.

The phase average samples translates of one quasiperiodic potential. These configurations are correlated, share the spectral gaps of the infinite system and differ only in which resonances of the finite ring fall in the bias window, so the bootstrap intervals over phases are indicative, and the phase average is not an average over independent random realizations. Uncorrelated disorder is treated separately in Sec.~\ref{sec:disorder}.

\subsection{Contact geometry}\label{sec:contactgeom}

\begin{table}[tbp]
\caption{Contact models at moderate modulation ($\alpha<1$, $0.5\le W\le1.5$; $N=34$, $\omega=2$; the same eight AAH phases for all rows). $\langle\Ib\rangle$: static current; gains as in Table~\ref{tab:main}; inel.: inelastic share of the field-drive current. Shared: three sites sharing one lead mode; independent: independent channels at the three sites; one site, $3\gamma$: a single contact site of coupling $3\gamma$. $c$ is the weight of the shared lead mode in $\Gamma_\ell=\gamma[c\,v^\ell v^{\ell T}+(1-c)\,{\rm diag}(v^\ell)]$. The last three rows change the amplitudes of the shared mode, with the same $|v^\ell|^2$.}
\label{tab:contacts}
\centering\small\setlength{\tabcolsep}{2.5pt}
\begin{tabular}{lccccc}
\toprule
& $\langle\Ib\rangle$ & field & hop. & site $1$ & inel.\\
\midrule
shared, $32$ phases & $0.0066$ & $2.49$ & $1.99$ & $2.54$ & $68$\\
independent, $32$ phases & $0.0219$ & $1.40$ & $1.17$ & $1.37$ & $51$\\
\midrule
shared ($c=1$) & $0.0087$ & $2.09$ & $1.89$ & $2.07$ & $63$\\
$c=0.9$ & $0.0134$ & $1.65$ & $1.49$ & -- & $58$\\
$c=0.5$ & $0.0234$ & $1.32$ & $1.18$ & -- & $50$\\
independent ($c=0$) & $0.0297$ & $1.22$ & $1.11$ & $1.13$ & $46$\\
one site, $3\gamma$ & $0.0251$ & $1.20$ & $1.22$ & $1.04$ & $43$\\
shared, $v=(1,0.5,1)$ & $0.0079$ & $2.24$ & $1.86$ & $2.07$ & $68$\\
shared, $v=(1,1.5,1)$ & $0.0125$ & $1.65$ & $1.56$ & $1.63$ & $55$\\
shared, $v=(1,-1,1)$ & $0.0087$ & $2.10$ & $1.88$ & $1.58$ & $63$\\
\bottomrule
\end{tabular}
\end{table}

Table~\ref{tab:contacts} repeats the calculation for other contact models. With three independent channels the static current at moderate modulation is $3.3$ times that of the shared mode, and the gains fall to $1.2$--$1.4$. At $\omega=2$ the driven current with the shared mode stays below the static current with independent channels for every drive. One contact site of coupling $3\gamma$, with the same total coupling, gives gains of $1.0$--$1.2$. The interpolation between independent channels and the shared mode shows that the gains need the shared mode to dominate. Unequal amplitudes $v^\ell=(1,x,1)$ move the antiresonance, which in the uniform ring lies at $E=-xt$. For $x=0.5$ it moves toward the band center, the static current changes little ($0.0079$) and the gains stay at $1.9$--$2.2$. For $x=1.5$ it moves below the bias window, the static current rises to $0.0125$ and the gains fall to $1.6$--$1.7$. The filter therefore survives moderately unequal couplings, and its effect depends on where the antiresonance lies relative to the window. For $x=-1$ the gauge transformation of Sec.~\ref{sec:leads} maps the ring onto $x=1$ with the bias reversed and $\phi_{\rm AAH}\to\phi_{\rm AAH}+\pi$, and the computed currents agree to $10^{-11}$: the global drives gain as for $x=1$, and the site-$1$ drive gains $1.6$, its value for reversed bias on the same phases.

\subsection{Localized and extended window states}\label{sec:locext}

\begin{table*}[tbp]
\caption{Gains at moderate modulation ($\alpha<1$, $0.5\le W\le1.5$; $32$ AAH phases) separately for points whose bias-window states are localized ($D_2<0.5$) or extended in the scaling analysis of Sec.~\ref{sec:static}, for both contact models. The number of grid points is in parentheses. Brackets: $95\%$ bootstrap intervals.}
\label{tab:locext}
\centering\small\setlength{\tabcolsep}{4pt}
\begin{tabular}{lcccc}
\toprule
& static $\langle\Ib\rangle$ & field & hopping & site $1$\\
\midrule
shared lead mode, localized (20) & $0.0014$ & $3.58$ $[3.0,4.5]$ & $3.09$ $[2.6,3.8]$ & $3.15$ $[2.4,4.2]$\\
shared lead mode, extended (15) & $0.0134$ & $2.33$ $[2.0,2.8]$ & $1.83$ $[1.6,2.1]$ & $2.45$ $[2.0,3.0]$\\
independent channels, localized (20) & $0.0037$ & $2.35$ $[2.1,2.6]$ & $1.65$ $[1.5,1.8]$ & $2.17$ $[1.8,2.5]$\\
independent channels, extended (15) & $0.0461$ & $1.29$ $[1.2,1.4]$ & $1.12$ $[1.1,1.2]$ & $1.28$ $[1.2,1.4]$\\
\bottomrule
\end{tabular}
\end{table*}

The scaling analysis of Sec.~\ref{sec:static} divides the $35$ points with $\alpha<1$ and $0.5\le W\le1.5$ into $20$ points with localized window states ($D_2<0.5$) and $15$ with extended ones (Table~\ref{tab:locext}). Where the window states are extended, independent channels raise the static current from $0.013$ to $0.046$, and the drives then gain only $1.1$--$1.3$. There the suppression is mostly the contact filter, and the gain goes with it. Where the window states are localized, independent channels raise the static current only from $0.0014$ to $0.0037$, and gains of $1.7$--$2.4$ survive, against $3.1$--$3.6$ with the shared mode. Section~\ref{sec:locchan} identifies the channel that carries this part of the gain.

\subsection{Uncorrelated disorder}\label{sec:disorder}

We replaced the AAH potential by uncorrelated uniform disorder with the same root-mean-square value $W/\sqrt2$, with $32$ realizations at each point. At equal rms value the disordered ring is less suppressed (static current $0.015$ at moderate modulation), and the field and hopping drives hardly raise its current ($1.04$ and $0.92$). Since the gains grow with the suppression, we also compare at matched static current, pairing each $W$ of the AAH ring with the disorder strength $W'$ at which the static current averaged over $\alpha<1$ is about the same: $(W,W')=(0.75,1.25)$, $(1,1.5)$ and $(1.5,1.75)$. The field-drive gains are then $2.7$, $3.6$ and $3.4$ for the AAH ring against $1.1$, $1.2$ and $1.3$ with disorder, and the hopping-drive gains are $2.4$, $2.9$ and $3.2$ against $1.2$, $1.5$ and $1.4$.

The filter is weaker with disorder: in the three pairs the window states put $30$--$32\%$ of their contact weight in the bright combination, against $20$--$24\%$ for the AAH ring. The energies on the three contact sites decide most of this. The AAH energies obey $\epsilon_{n-1}+\epsilon_{n+1}=2\cos(2\pi b)\,\epsilon_n$, so the potential on each contact has a fixed structure that random energies lack. Replacing only the six contact-site energies of the AAH ring by random ones of the same rms value raises the bright fraction of the window states to $27$--$31\%$ at $0.75\le W\le1.5$, and giving a disordered ring the AAH energies on its contact sites lowers it to $21$--$25\%$. In transport the contact energies explain part of the difference. At $W=1$ the field-drive gain of the AAH ring falls from $3.6$ to $2.1$ when its contact energies are randomized, at a similar static current ($0.0037$ against $0.0044$), while a disordered ring with AAH contact energies gains $1.2$--$1.4$ at $1\le W\le1.5$. The rest comes from the spectrum of the ring itself. For the field and hopping drives the large gains of Sec.~\ref{sec:shared} thus need both the shared lead mode and the quasiperiodic potential.

\section{Mechanism}\label{sec:mechanism}

We now ask which mechanism produces the gain. Photon-assisted transmission appears as current in the sidebands $k\neq0$ (Secs.~\ref{sec:sideband}--\ref{sec:freq}). A change of the effective Hamiltonian acts through the elastic channel and would persist at high frequency (Sec.~\ref{sec:freq} and Appendix~\ref{app:hf}). The role of localization is examined in Sec.~\ref{sec:locchan}, and contact-assisted injection in Sec.~\ref{sec:contactdrive}.

\subsection{Photon sidebands}\label{sec:sideband}

\begin{figure*}[tbp]
\centering
\includegraphics[width=\textwidth]{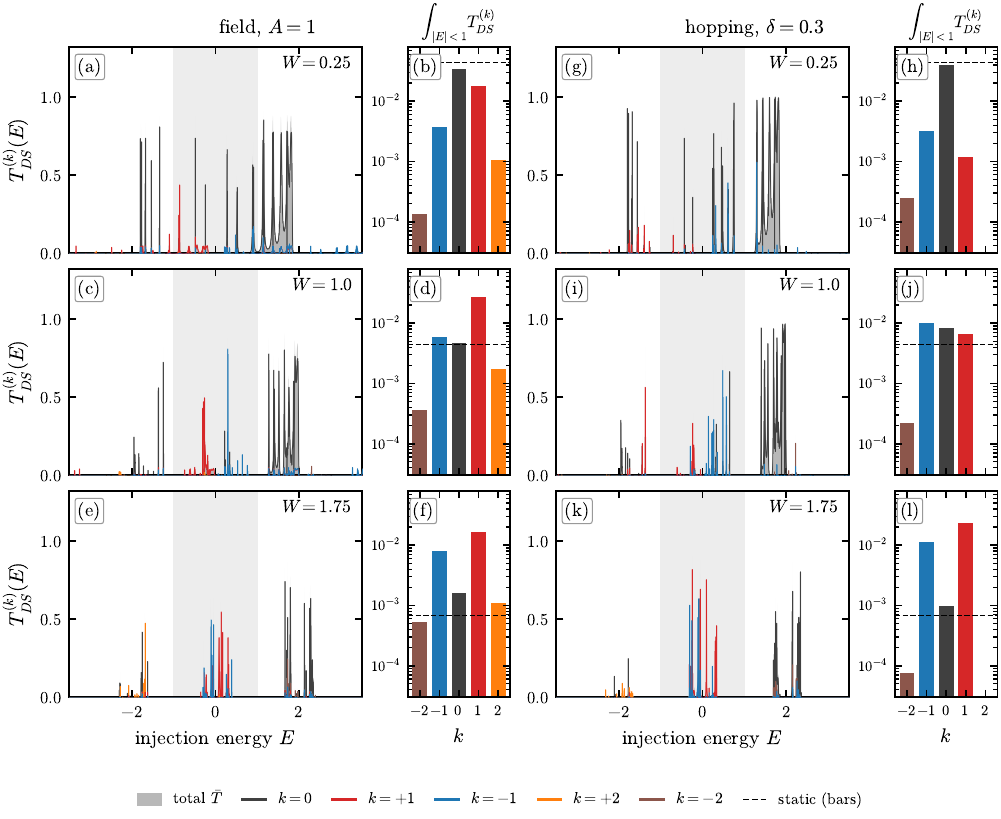}
\caption{Sideband-resolved transmission $T^{(k)}_{DS}(E)$ at $\alpha=0.8$, $\omega=2$, $\phi_{\rm AAH}=0$ for $W=0.25$, $1$ and $1.75$. Left: field drive, $A=1$; right: hopping drive, $\delta=0.3$. Gray area: total transmission; shaded band: bias window $|E|<1$. Bar panels give $\int_{|E|<1}dE\,T^{(k)}_{DS}$ for each sideband on a log scale, with the static value as a dashed line.}
\label{fig:sideband}
\end{figure*}

Figure~\ref{fig:sideband} splits the transmission into sidebands at $\alpha=0.8$ for weak, moderate and strong modulation. At $W=0.25$ the elastic channel dominates. At $W=1$ and $1.75$ the static weight in the bias window is smaller by factors of $10$ and $65$, the elastic weight stays near the static value, and the one-photon sidebands carry four to fifty times the static weight. Two-photon weights are at least ten times smaller. Appendix~\ref{app:elinel} follows the elastic and inelastic currents with $W$, $\alpha$, amplitude and frequency, and explains why the hopping drive lowers the current in the clean ring at $\omega=2$. In the phase-averaged results, inelastic channels carry $42\%$ (hopping), $68\%$ (field) and $80\%$ (site $1$) of the bias-driven current at moderate modulation (Table~\ref{tab:main}).

\subsection{Energy-resolved picture}\label{sec:eres}

\begin{figure*}[tbp]
\centering
\includegraphics[width=\textwidth]{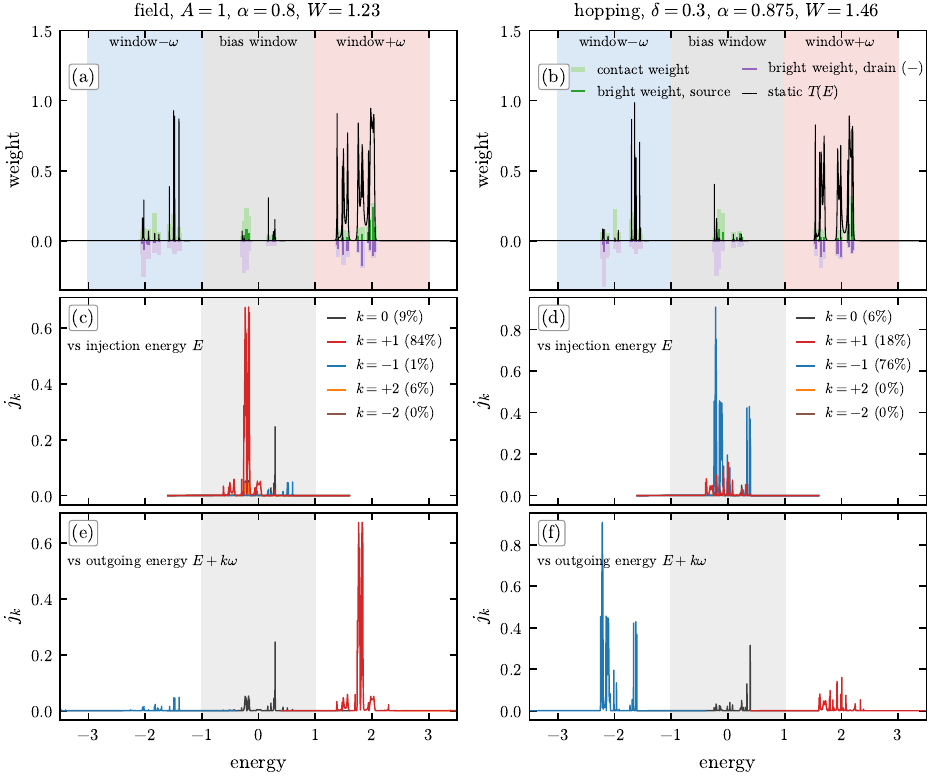}
\caption{Energy-resolved picture at two points with large gain and extended window states ($\omega=2$, $V=2$, $\phi_{\rm AAH}=0$). Left: field drive ($A=1$) at $\alpha=0.8$, $W=1.23$; right: hopping drive ($\delta=0.3$) at $\alpha=0.875$, $W=1.46$. (a),(b) Static ring: contact weight $\sum_{p\in\ell}|\psi_p|^2$ of each eigenstate (light bars) and its bright part $|v^{\ell T}\psi|^2/3$ (dark bars), at the source (up) and the drain (down), with the static transmission (black). Shading marks the bias window and the window shifted by $\pm\omega$. (c),(d) Bias-driven current $j_k$ of each sideband against injection energy; the legend gives each sideband's share of $\Ib$. (e),(f) The same against outgoing energy $E+k\omega$.}
\label{fig:eres}
\end{figure*}

Figure~\ref{fig:eres} resolves the current in energy at two points where the window states are extended and the static current is small because of the filter. The drives raise $\Ib$ from $0.0022$ to $0.053$ (field) and from $0.0026$ to $0.047$ (hopping). Almost none of the contact weight of the window states is bright (at the drain, $0.3\%$ and $0.4\%$), whereas the states one quantum away, near $|E|\approx1.5$--$2.2$, carry $49\%$ and $44\%$ of their drain weight in the bright combination. In electron language the process is the following. At zero bias, electrons in source states with $-1<E<0$ leave for the drain after absorbing or emitting a quantum, through bright states at $E\pm\omega$. The bias empties these source states, and the missing flow carries $90\%$ (field) and $87\%$ (hopping) of the bias-driven current. For the field drive $84\%$ of the current goes through $k=+1$. For the hopping drive $76\%$ goes through $k=-1$ and $18\%$ through $k=+1$. The sideband that dominates is set by the matrix elements of each drive.

The split into $I_k$ is not unique (Sec.~\ref{sec:transmission}). In the net-exchange form of Moskalets and B\"uttiker~\cite{Moskalets}, $I=\sum_k\int dE\,\{T^{(k)}_{DS}(E)[f_S(E)-f_D(E+k\omega)]+T^{(k)}_{DD}(E)[f_D(E)-f_D(E+k\omega)]\}$, the drain-reflection terms sum to zero over $k$ (to $10^{-7}$ at both points), so that the source--drain terms alone give the total current. With only those terms the dominant sideband carries $80\%$ (field) and $73\%$ (hopping) of $\Ib$; assigning the drain-reflection terms to their $k$ gives $71\%$ for both. In every form one-photon processes dominate. The gain is also not a matter of the bias window. At $\alpha=0.8$, $W=1.23$ the static current reaches the driven $\Ib$ only at $V\approx3.5$, when the window itself reaches the bright states (Appendix~\ref{app:checks}).

\subsection{Fermi level}\label{sec:fermi}

\begin{figure*}[tbp]
\centering
\includegraphics[width=\textwidth]{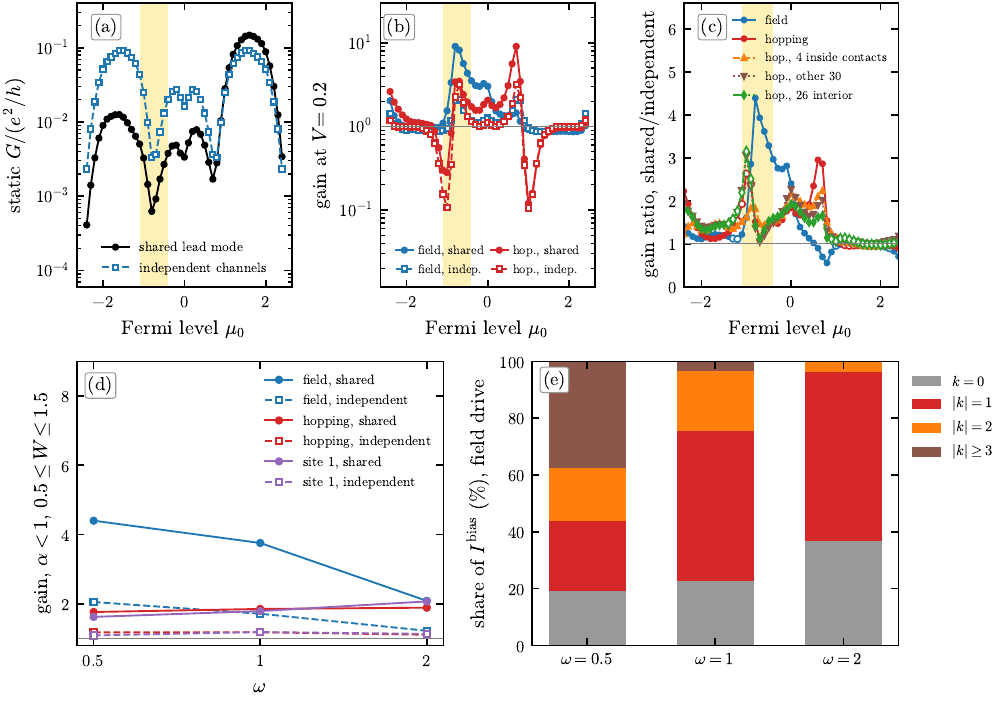}
\caption{Tests of the mechanism ($\alpha<1$, $0.5\le W\le1.5$; eight AAH phases). (a) Static linear-response conductance $G=I/V$ at $V=0.2$ against the Fermi level $\mu_0$, for the shared lead mode and for independent channels. (b) Gain of the field ($A=1$) and hopping ($\delta=0.3$) drives at $V=0.2$, $\omega=2$. (c) Ratio of the gains with the shared mode and with independent channels at the same $\mu_0$, for the field and hopping drives and for the hopping drive restricted to the four bonds inside the contacts, to the other $30$ bonds (including the four that join a contact site to its outer neighbor), or to the $26$ bonds that touch no contact site. Open symbols: both gains are below one, so the ratio compares two suppressions. Shaded: Fermi levels at which the window lies on the antiresonance of the bright fraction (Fig.~\ref{fig:bright}). (d) Gain at $V=2$ against $\omega$ for the field drive ($A=1$), the hopping drive ($\delta=0.3$) and a drive on site $1$ ($A=1$), for both contact models. (e) Share of the field-drive current carried by $|k|$-photon processes (shared lead mode).}
\label{fig:tests}
\end{figure*}

If the gain comes from bypassing the dark states, it should depend on where the bias window lies relative to the antiresonance. Figure~\ref{fig:tests}(a)--(c) moves the Fermi level $\mu_0$ at small bias, $V=0.2$, which also gives the linear-response conductance that an experiment would measure first. With the shared lead mode the static conductance is strongly particle--hole asymmetric. It is small for $-1.2\lesssim\mu_0\lesssim0.9$ and large near the upper band edge, while with independent channels it is symmetric in $\mu_0$. Both contact models show conductance dips at $\mu_0\approx\pm0.75$, which come from the spectrum of the ring. The field-drive gain with the shared mode peaks at $9.1$ for $\mu_0=-0.8$, is $3.0$--$4.4$ for $-0.5\le\mu_0\le0$, and falls below one ($0.86$--$0.95$) for $\mu_0\ge0.9$, where the window states are already bright. With independent channels it is $0.9$--$2.1$, largest on the conductance dips. The ratio of the two gains at the same $\mu_0$ [Fig.~\ref{fig:tests}(c)] removes the part that comes from the ring spectrum. For the field drive it peaks at $4.4$ at $\mu_0=-0.8$, on the antiresonance, and returns to about one by $\mu_0=0.5$, as the dark-to-bright picture predicts.

The hopping drive does not follow the antiresonance. Its gain with the shared mode peaks at $9.1$ for $\mu_0=+0.7$, and the ratio of the two gains peaks at $3.0$ at $\mu_0=+0.6$, where the window states are already fairly bright. One contribution is contact-local. The antiphase drive modulates the two bonds inside each contact with opposite signs, and on the source sites $\{N,1,2\}$ it couples the bright combination $b$ directly to the odd dark one $d_1=(\vert N\rangle-\vert2\rangle)/\sqrt2$, with $\langle d_1\vert\Delta H(t)\vert b\rangle=-\sqrt{2/3}\,\delta\cos\omega t$. This channel does not depend on the bright fraction $f_b(E)$, much like the drive on site $1$ (Sec.~\ref{sec:contactdrive}).

We split the hopping drive to test this. Driving only the four bonds inside the contacts gives a ratio of $1.4$--$2.2$ for $-1\le\mu_0\le0.8$. Driving the other $30$ bonds, which include the four that join a contact site to its outer neighbor, gives ratios of $1.7$--$2.3$ between $\mu_0=-0.1$ and $0.7$. Driving only the $26$ bonds that touch no contact site still gives $1.5$--$1.9$ for $-0.5\le\mu_0\le0.7$. Since the ratio largely removes the ring spectrum, this interior part is neither contact-local mixing nor a spectral effect, and we leave its origin open. At $\mu_0=0.6$ the full drive's ratio, $3.0$, exceeds that of every part ($2.1$ inside the contacts, $1.9$ for the other $30$ bonds, $1.6$ for the interior), so the parts act together. Near $\mu_0=-1$ the full drive and its parts outside the contacts lower the current with both contact models, with gains of $0.26$--$0.83$ for the shared mode and $0.08$--$0.35$ for independent channels, and their ratios of up to $3.2$ there compare two suppressions [open symbols in Fig.~\ref{fig:tests}(c)]. Elsewhere no part alone peaks at the antiresonance or reproduces the peak of the full drive; part of the enhancement is contact-local and part comes from the interior bonds. The antiresonance test applies to the field drive only.

\subsection{Frequency}\label{sec:freq}

\begin{figure*}[tbp]
\centering
\includegraphics[width=0.85\textwidth]{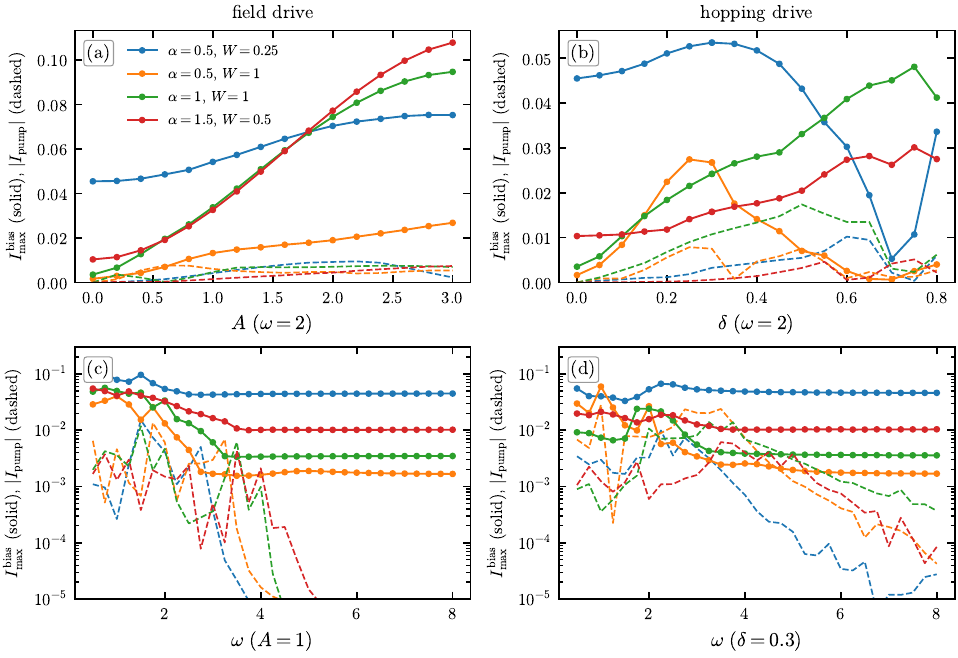}
\caption{$\Ib$ (solid) and $|\Ip|$ (dashed) at $(\alpha,W)=(0.5,0.25)$, $(0.5,1)$, $(1,1)$ and $(1.5,0.5)$ ($\phi_{\rm AAH}=0$), against drive amplitude at $\omega=2$ (a,b) and against frequency at $A=1$ and $\delta=0.3$ (c,d). Left: field drive; right: hopping drive.}
\label{fig:ampfreq}
\end{figure*}

The gain also depends on how the sideband ladder reaches the bright states [Fig.~\ref{fig:tests}(d),(e)]. Below $\omega=2$ the field-drive gain keeps growing, from $2.1$ at $\omega=2$ to $3.8$ at $\omega=1$ and $4.4$ at $\omega=0.5$ on the eight control phases. Multiphoton processes take over: $|k|\ge2$ carries $24\%$ of the current at $\omega=1$ and $56\%$ at $\omega=0.5$, where the Tien--Gordon argument $A/\omega$ at the contacts reaches $2$. At $\omega\le1$ the driven current with the shared lead mode ($0.033$--$0.039$) exceeds the static current with independent channels ($0.030$). The extra low-frequency gain is only partly a filter effect, since with independent channels the field drive also gains more at low frequency ($1.7$ and $2.1$). The hopping and site-$1$ drives do not gain more below $\omega=2$ ($1.6$--$1.9$). The low-frequency gain is photon assisted and not adiabatic. At the six single configurations of Figs.~\ref{fig:eres} and~\ref{fig:ampfreq}, averaging the static current over the instantaneous Hamiltonian of the field drive changes it by factors of $0.4$--$3.0$, against $1.7$--$27$ for the driven current at $\omega=0.25$--$1$. The condition for a large gain is therefore that the ladder of sidebands, one or several quanta wide, reach bright states from the nearly dark window states.

At the four single configurations of Fig.~\ref{fig:ampfreq} the field-drive $\Ib$ grows with $A$ up to $A=3$ at three of the points, while the hopping drive is non-monotonic: at $\alpha=0.5$ it peaks at $\delta\approx0.25$--$0.3$ and collapses near $\delta\approx0.7$, past the point $\delta=t_1$ where $t_1(t)$ changes sign during the period. Above the bandwidth the gain disappears. $\Ib$ returns to within $5\%$ of its static value between $\omega\approx3.3$ and $7$ and $|\Ip|$ drops by one to four orders of magnitude between $\omega=2$ and $8$. The high-frequency effective Hamiltonian, whose bonds for the field drive at $\omega\ge2$ are within $0.2\%$ of the static ones, would leave the current unchanged (Appendix~\ref{app:hf}). A change of the effective Hamiltonian is therefore not the mechanism. At equal drive strength $s$ (Sec.~\ref{sec:drives}) the field and hopping drives give similar gains, which grow from $1.5$ and $1.9$ at $s=0.21$ to $2.8$ at $s=0.50$ (eight phases).

\subsection{Localized window states}\label{sec:locchan}

\begin{figure*}[tbp]
\centering
\includegraphics[width=\textwidth]{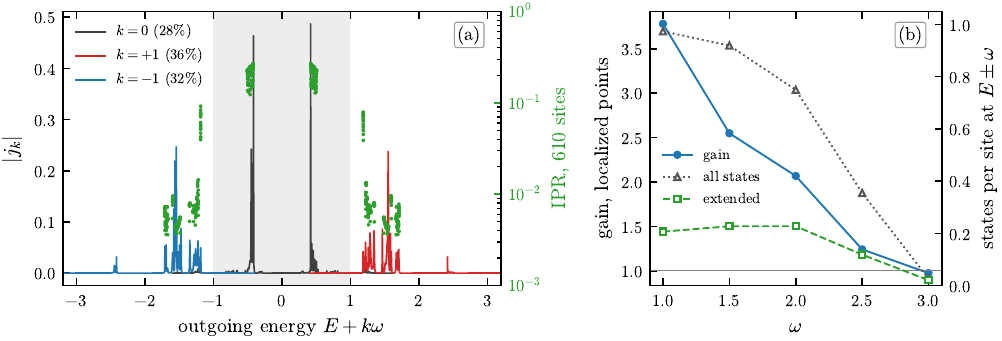}
\caption{The channel at localized points (field drive, $A=1$, independent channels). (a) Bias-driven current $|j_k|$ of the sidebands $k=0,\pm1$ against outgoing energy at $(\alpha,W)=(0.5,1)$, $\phi_{\rm AAH}=0$, $\omega=2$, with the share of each sideband in the legend. Green: IPR of the eigenstates of a $610$-site ring with the same parameters (right axis). (b) Gain at the $20$ localized points of Table~\ref{tab:locext} (eight phases) against $\omega$, and the number of all states and of extended states (IPR $<0.03$) per site of the $610$-site ring with energies within the window shifted by $\pm\omega$ (right axis).}
\label{fig:loc}
\end{figure*}

Figure~\ref{fig:loc} shows the channel that carries the gain where the window states are localized and the contacts are independent. At $(\alpha,W)=(0.5,1)$ the window states have ${\rm IPR}\approx0.21$ in rings of $144$ and $610$ sites, while the states with $1<|E|<2.5$ are extended. The field drive raises the current from $0.011$ to $0.030$, and the sidebands $k=+1$ and $k=-1$ carry $36\%$ and $32\%$ of it, entering extended states above and below the window [Fig.~\ref{fig:loc}(a)]. The gain needs states at $E\pm\omega$ [Fig.~\ref{fig:loc}(b)]. Averaged over the localized points it falls from $3.8$ at $\omega=1$ to $2.1$ at $\omega=2$, $1.2$ at $\omega=2.5$ and $0.97$ at $\omega=3$, where the shifted window lies almost entirely outside the band. The number of all states in the shifted window falls in step, from $0.97$ to $0.03$ per site, while the extended fraction of these states rises, so the frequency dependence alone does not show that the target states must be extended. That evidence is Fig.~\ref{fig:loc}(a), where the sideband current lands on extended states.

Whether the drive also delocalizes the window states of the isolated ring depends on the system size. In the $34$-site ring the golden-rule rates of the window states into states at $E\pm\omega$ are $7$ to $50$ times smaller than the level spacing, so the drive only hybridizes each window state with a few near-resonant levels; the inverse participation ratio of the Floquet states falls by up to a factor of two. Appendix~\ref{app:floq} gives this analysis. We make no claim about the infinite system.

\section{Contact-selective driving}\label{sec:contactdrive}

\subsection{Contacts and interior}\label{sec:where}

\begin{table}[tbp]
\caption{Where the drive acts: gains at moderate modulation ($\alpha<1$, $0.5\le W\le1.5$; eight AAH phases; $A=1$, $\delta=0.3$). $\lambda$: fraction of the field-drive potential followed by the electrodes, $\lambda U_\ell\cos\omega t$. Contact bonds are the eight bonds that touch a contact site.}
\label{tab:where}
\centering\small\setlength{\tabcolsep}{4pt}
\begin{tabular}{lc}
\toprule
& gain\\
\midrule
field drive, electrodes fixed ($\lambda=0$) & $2.09$\\
static ring, electrodes oscillating (Tien--Gordon) & $1.78$\\
electrodes following, $\lambda=0.25$ & $1.76$\\
electrodes following, $\lambda=0.5$ & $1.52$\\
electrodes following, $\lambda=0.75$ & $1.36$\\
electrodes co-moving ($\lambda=1$) & $1.30$\\
field on the six contact sites only & $2.95$\\
field on the other $28$ sites only & $2.45$\\
hopping drive, all bonds & $1.89$\\
hopping drive, eight contact bonds only & $2.30$\\
hopping drive, other $26$ bonds only & $1.70$\\
\bottomrule
\end{tabular}
\end{table}

Table~\ref{tab:where} uses eight AAH phases, on which the full field drive gains $2.09$ at moderate modulation. For the field drive, the two references of Sec.~\ref{sec:transmission} separate the contacts from the ring interior. A static ring between electrodes that oscillate against their contact sites (Tien--Gordon) gains $1.78$ at moderate modulation, and a driven ring whose electrodes oscillate together with their contact sites gains $1.30$. Gains need not add, but the excess gains of the two references, $0.78$ and $0.30$, sum to $1.08$, close to the $1.09$ of the full drive. As a rough split, the ac potential step at the contacts thus gives about $70\%$ of the field-drive gain. Driving only the six contact sites gives $2.95$, and driving only the other $28$ sites gives $2.45$, both more than the full drive. Each partial drive creates an ac step of amplitude close to $A$ on the bonds that join a contact site to its ring neighbors, across which an electron can absorb or emit a quantum on entering or leaving the contact. In the full drive neighboring sites move almost together, the step on these bonds is only $2A\sin(\pi/N)\approx0.18A$, and inside the ring most of the drive can be removed by a gauge transformation (Sec.~\ref{sec:drives}). The hopping drive works through both the contacts and the ring interior, and more strongly through the contacts. Modulating only the eight bonds that touch a contact site gives $2.30$, more than modulating all bonds ($1.89$), and modulating only the other $26$ bonds gives $1.70$. Four of the eight are the bonds inside the contacts, which couple the bright combination directly to a dark one (Sec.~\ref{sec:fermi}).

The ac flux, whose effect depends on how the field threads the contact loops, is treated in Appendix~\ref{app:flux}.

\begin{figure*}[tbp]
\centering
\includegraphics[width=0.9\textwidth]{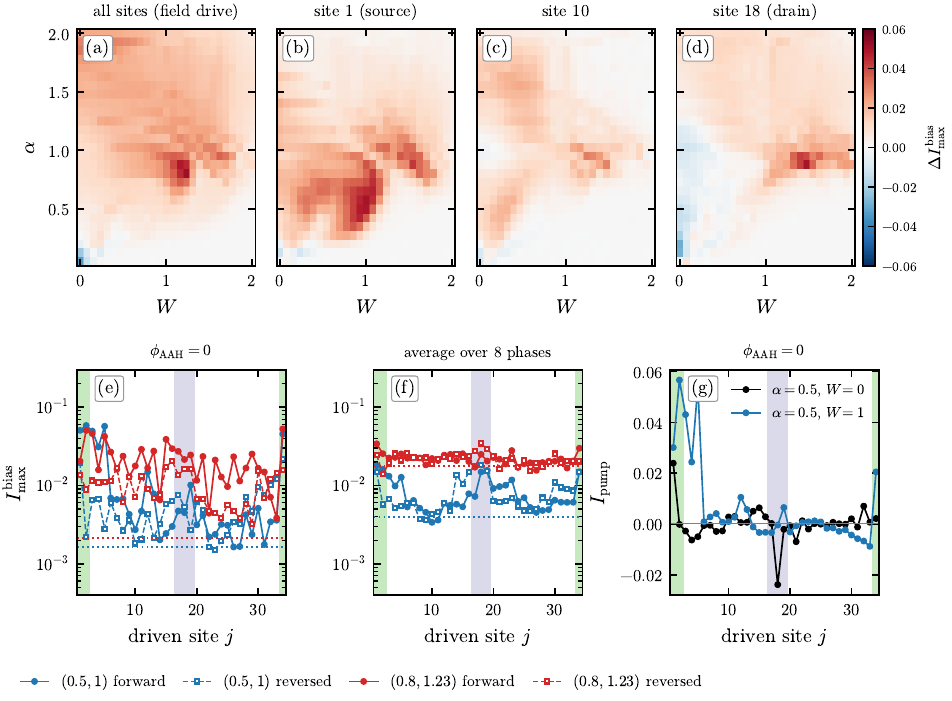}
\caption{Driving a single ring site, $\epsilon_j\to\epsilon_j+A\cos\omega t$ with $A=1$, $\omega=2$. (a)--(d) Change of $\Ib$ relative to the static ring at $\phi_{\rm AAH}=0$ for the field drive and for driving only site $1$ (center of the source contact), site $10$ (midway along one arm) and site $18$ (center of the drain contact). (e),(f) $\Ib$ against the driven site $j$ at $(\alpha,W)=(0.5,1)$ and $(0.8,1.23)$, for forward ($\mu_S<\mu_D$, Sec.~\ref{sec:transmission}; filled symbols) and reversed bias ($\mu_S>\mu_D$; open symbols), at $\phi_{\rm AAH}=0$ (e) and averaged over eight AAH phases (f). Dotted lines: static ring. Green and purple bands mark the source and drain contact sites. (g) Pumped current against $j$ at $\alpha=0.5$ for $W=0$ and $W=1$ ($\phi_{\rm AAH}=0$).}
\label{fig:site}
\end{figure*}

\subsection{Driving one contact site}\label{sec:site}

Driving a single site of a clean chain produces Fano resonances and Floquet bound states~\cite{Thuberg,Agarwala}. Here the variable of interest is the position of the driven site relative to the contacts (Fig.~\ref{fig:site}). Averaged over $32$ phases, driving site $1$ alone gains $2.5$ at moderate modulation with forward bias, as much as the field drive, and $1.9$ with the bias reversed (Table~\ref{tab:main}). For $\phi_{\rm AAH}=0$ at $\alpha=0.5$, $W=1$ and forward bias, driving any of the six sites $j=34,1,\dots,5$ raises the current from $0.0017$ to $0.03$--$0.06$, while driving any other site gives at most $0.015$; with the bias reversed only sites $34$ and $1$ still help, with $0.022$ and $0.020$ [Fig.~\ref{fig:site}(e)]. After averaging over eight phases [Fig.~\ref{fig:site}(f)], sites at either contact help, sites midway between the contacts give $0.003$--$0.007$ against a static $0.0039$, and the preferred contact follows the bias. At forward bias the source sites give up to $0.018$ and the drain sites $18$ and $19$ give $0.015$--$0.016$; at reversed bias the drain sites $17$ and $18$ give $0.018$ and the source sites $1$ and $34$ give $0.015$. At moderate modulation the gain therefore comes mainly from driving sites at the contacts, and part of it is the photon-assisted tunneling of the Tien--Gordon reference, since a driven contact site oscillates against its electrode.

\subsection{Why one contact site is enough}\label{sec:whysite}

A driven contact site oscillates against its electrode, so an electron from the lead can enter the ring after absorbing or emitting a quantum. With a shared lead mode the states one quantum above the window are bright where the window states are dark (Sec.~\ref{sec:dark}), so this photon-assisted injection bypasses the filter. The Tien--Gordon reference, which contains only this effect, gains $1.78$ on the eight phases of Table~\ref{tab:where}. Driving all six contact sites with the field profile, which adds an ac step between each contact site and its undriven neighbor, gains $2.95$, and driving site $1$ alone gains $2.07$. A potential on the central contact site also mixes the bright and dark combinations of the contact amplitudes. In the basis $b=(1,1,1)/\sqrt3$, $d_1=(1,0,-1)/\sqrt2$, $d_2=(1,-2,1)/\sqrt6$ of the source sites $(N,1,2)$, a potential $A\cos\omega t$ on site $1$ has $\langle b|V|d_2\rangle\approx-0.47A\cos\omega t$, whereas the field profile $(0.98,1,0.98)A$ gives $-0.008A$. This mixing adds to the single-site drive but is not needed for the gain, since the drives in which it nearly vanishes gain as much or more.

Both the single-site drive and the field drive need the shared lead mode. With independent channels they gain $1.13$ and $1.22$, and with a single contact site of coupling $3\gamma$, where there are no dark combinations, $1.04$ and $1.20$ (eight phases, Table~\ref{tab:contacts}). The preference for the source contact follows from the energy-resolved picture. Most of the extra current is the photon-assisted outflow from source states that the bias has emptied (Sec.~\ref{sec:eres}), and reversing the bias, which puts site $1$ in the contact at the higher chemical potential, lowers the gain of the site-$1$ drive from $2.54$ to $1.93$ while leaving the global drives unchanged.

\section{Possible realizations}\label{sec:experiment}

The large gains need electrodes that couple coherently to several ring sites through one mode (Sec.~\ref{sec:contactgeom}). Gate-defined quantum-dot arrays offer tunable site energies and tunnel couplings~\cite{Hensgens,Kiczynski} and photon-assisted tunneling at microwave frequencies~\cite{Kouwenhoven,Platero}, but they are not a good match. Each dot usually couples to its own lead, and the charging energy exceeds the tunnel couplings by orders of magnitude, so a single-particle model of a ring of dots in the Coulomb-blockade regime does not apply. Two other platforms fit better.

The first is a molecular ring anchored to each electrode at several atoms. Multi-anchor contacts are common in molecular electronics, and the conductance of such junctions is governed by interference between the anchoring points~\cite{Lambert}. Charging energies are large there as well, but transport through the molecular orbitals is often coherent and off-resonant. For hoppings of order $1$~eV the drive at $\omega\approx2t_2$ would be optical. Terahertz driving matches $\omega\approx2t_2$ only for weakly coupled units with $t_2$ of a few meV, such as rings of weakly coupled molecular subunits.

The second is a cold-atom transport setup, in which two atomic reservoirs connected through a mesoscopic channel have been used to study conductance, and in which the channel can be patterned optically~\cite{Krinner}. Atoms are effectively noninteracting when the scattering length is tuned to zero, quasiperiodic potentials and periodic driving are standard~\cite{Roati,Meier,Dotti}, and a contact in which one reservoir mode feeds several lattice sites could in principle be engineered with a narrow optical waist. Here the lattice hopping is of order hundreds of hertz, and drives at $\omega\approx2t_2$ are easily reached by modulating the lattice.

In either platform the experiment that isolates the contact filter compares contacts that share one mode with contacts that couple independently, at moderate modulation. A shared mode needs an electrode whose transverse coherence covers all three contact sites, such as a single-channel tip or a narrow optical waist. Independent coupling needs each site to see its own channel, or several channels whose phases at the three sites are uncorrelated, as with a wide multichannel electrode or three separately focused beams. The amplitudes $v=(1,x,1)$ can also be tuned within one contact, for instance through the tunnel barrier of the central site, which moves the antiresonance (Sec.~\ref{sec:contactgeom}). A gate that moves the Fermi level across the antiresonance is a simpler test with a single sample, for the field drive (Sec.~\ref{sec:fermi}). For a quantitative prediction the electrostatics matters. Chain leads and narrow-band reservoir dots leave the field-drive gain at $2.1$--$3.0$, electrodes that follow the ac field lower it to $1.3$, and a bias that drops partly inside the ring moves it between $1.5$ and $6.1$ (Appendix~\ref{app:brackets}), so the self-consistent potential is needed. Within these brackets, our results predict a static current about three times larger for independent coupling, a drive gain of about two for the shared mode and of $1.1$--$1.4$ for independent coupling, and, with a shared mode, a field-drive gain that is largest when the Fermi level lies near the antiresonance, about $0.8$ below the band center, and disappears near the upper band edge.

\section{Conclusions}\label{sec:conclusions}

In this work, we have investigated how periodic driving modifies coherent electronic transport in a quasiperiodic Su--Schrieffer--Heeger (SSH) ring whose electrodes couple to three ring sites through a single lead mode. Using a Floquet nonequilibrium Green's-function approach, we have examined several driving protocols and systematically compared shared-mode contacts with independent-channel contacts, quasiperiodic potentials with uncorrelated disorder, and global driving with local modulation. Our results show that the suppression of static transport and its partial recovery under periodic driving arise from an interplay between interference at the contacts, the spectral structure of the ring, and the availability of photon-assisted transport channels.

A central result is the identification of a dark-contact filter associated with the rank-one coupling of each electrode to multiple sites. In the uniform-ring limit, the corresponding bright amplitude has an energy dependence proportional to $1+E/t$, producing an antiresonance that suppresses the coupling of states over a particular energy range to the electrodes. Dimerization and quasiperiodic modulation modify this structure without necessarily eliminating its asymmetry. This contact-induced filtering accounts for a substantial, although not exclusive, part of the suppression of static current: in the parameter regimes considered, the reduction is approximately a factor of $1.6$ in the clean ring and about a factor of $5$ at $W=1$--$1.25$, corresponding to roughly $40\%$ of the total suppression on a logarithmic scale. These findings demonstrate that the reduced conductance cannot be attributed to localization in the ring alone; interference encoded in the electrode--ring coupling also plays an important role.

Periodic driving partially overcomes this filtering by opening photon-assisted transport channels. In the moderate-modulation regime examined here, the phase-averaged bias-driven current typically increases by factors of approximately $2.0$--$2.5$ for the global drives considered. The Floquet interpretation is essential to understanding this enhancement: periodic driving couples different energy replicas, allowing transport channels associated with weakly coupled states in the bias window to acquire contributions from more strongly coupled channels at shifted energies. The resulting current enhancement depends on the relevant Floquet matrix elements, the spectral alignment of the participating channels, and their coupling to the electrodes. It should therefore not be interpreted as a universal one-to-one transition between isolated-ring eigenstates. Comparisons with independent-channel contacts and uncorrelated disorder further establish that the enhancement is conditional rather than universal. It is substantially reduced when the contacts no longer share a common lead mode, while the response to uncorrelated disorder is generally weaker than that to the quasiperiodic potential under the conditions studied. The gain also varies with ring size, bias configuration, driving frequency, and modulation strength.

The calculations further distinguish photon-assisted transport through the open system from changes in the localization properties of the corresponding isolated ring. When states in the bias window are localized, the drive can facilitate transport through states at shifted energies that couple more effectively to the electrodes, provided suitable spectral channels are available. In the finite isolated ring, the same drive-induced coupling produces hybridization with a limited number of near-resonant levels; the results do not establish general delocalization in the thermodynamic limit. Likewise, the effectiveness of a local drive depends on the contact being driven and on the bias direction, reflecting the asymmetric roles of injection and extraction. Quantitative predictions also depend on the electrostatic potential profile and on how the applied drive is screened or follows the electrodes. These dependencies are important when assessing the robustness of the enhancement and translating the model into an experimental setting.

Overall, our results establish contact interference as an important control parameter in driven quasiperiodic quantum transport and show how Floquet-assisted channels can partially circumvent contact-induced filtering. The predicted enhancement is most relevant to systems in which a common electrode mode coherently couples to multiple sites, such as appropriately engineered molecular junctions or cold-atom transport structures. A particularly direct test would compare otherwise similar devices with shared-mode and independent-channel contacts while tuning the Fermi level across the contact antiresonance. Such a comparison would help separate contact filtering from localization-related effects and assess the role of photon-assisted transport. More broadly, the results demonstrate that the response of a periodically driven quantum conductor is determined not only by its internal spectrum but also by the structure of its coupling to external reservoirs.

\appendix

\section{Numerical checks}\label{app:checks}

\textit{Self-energy and static limit.} The broadening in Eq.~\eqref{eq:GF} is the retarded self-energy of Ref.~\cite{Sridhar}. At zero amplitude the blocks $\mc G_{k0}$, $k\neq0$, vanish, $\mc G_{00}(E)$ agrees element by element with direct inversion of Eq.~\eqref{eq:Gstatic}, and $T^{(0)}_{DS}$ agrees with ${\rm Tr}[\Gamma_SG^r\Gamma_DG^a]$ (Table~\ref{tab:checks}).

\textit{Unitarity.} With rank-one contacts each electrode carries one channel, the Floquet scattering matrix is $S^{(k)}_{\ell'\ell}=\delta_{\ell'\ell}\delta_{k0}-i\gamma\,v^{\ell'T}\mc G_{k0}v^\ell$~\cite{FisherLee,Moskalets}, and $\mc G-\mc G^\dagger=-i\mc G(\Gamma_S+\Gamma_D)\mc G^\dagger$ implies
\begin{equation}
\sum_k\Big[T^{(k)}_{DS}(E)+|S^{(k)}_{SS}(E)|^2\Big]=1.
\label{eq:unitarity}
\end{equation}
This identity holds only with the retarded broadening $-\tfrac{i}{2}(\Gamma_S+\Gamma_D)$ and the same $\Gamma_\ell$ in the transmissions; a different coefficient or the advanced sign violates it at order one, so it tests both the sign and the magnitude of the self-energy. We checked it over the whole energy range of the current integration for injection from both electrodes at six points in the $(\alpha,W)$ plane. The largest deviations are listed in Table~\ref{tab:checks}, and for the ac flux without loop threading it is $2.7\times10^{-12}$. Since the identity is exact in the truncated Sambe space, it says nothing about the cutoff $K$, which is checked below.

\textit{Direct inversion.} At three points and for all drives we also solved $(E-\mc M)x=v^\ell$ by LU factorization on $1600$ energies across the bias window. The largest difference from the pole expansion is below $10^{-11}$, and the currents agree to a relative $7\times10^{-13}$.

\begin{figure*}[tbp]
\centering
\includegraphics[width=\textwidth]{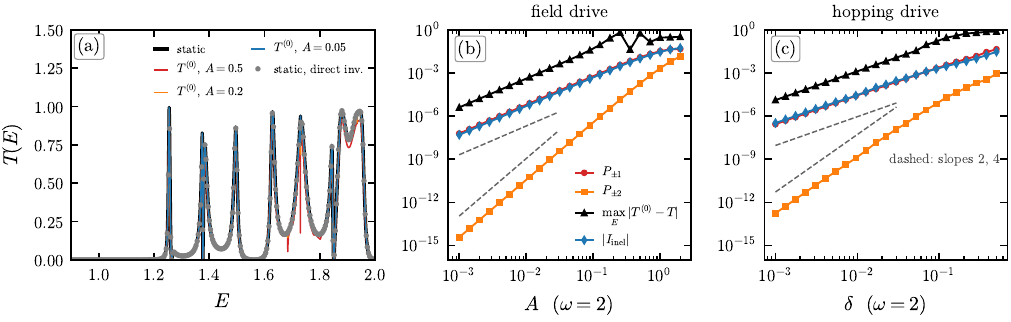}
\caption{Weak-drive limit at $(\alpha,W)=(0.8,1)$, $\omega=2$. (a) Elastic transmission $T^{(0)}(E)$ for the field drive at $A=0.5$, $0.2$ and $0.05$, compared with the static transmission (black) and direct inversion of the static Green's function (gray dots). (b),(c) One- and two-photon weights $P_{\pm1}$, $P_{\pm2}$, largest elastic deviation, and $|I_{\rm inel}|$ against the amplitude of (b) the field and (c) the hopping drive. Dashed lines have slopes 2 and 4.}
\label{fig:weak}
\end{figure*}

\textit{Weak-drive limit.} As the drive is switched off, the inelastic channels must close and the elastic transmission must return to the static one (Fig.~\ref{fig:weak}). To lowest order $\mc G_{k0}\approx G^r(E+k\omega)H_kG^r(E)$ for $k=\pm1$, so one-photon probabilities and the elastic correction scale as the square of the amplitude and two-photon probabilities as its fourth power. Fits for amplitudes below $0.03$ give these exponents for the window-integrated weights $P_{\pm k}=\int_{|E|<1}dE\,[T^{(k)}_{DS}+T^{(-k)}_{DS}]$, the largest deviation $\max_E|T^{(0)}-T|$ and the inelastic current (Table~\ref{tab:checks}). $P_{\pm1}/A^2$ stays within $5\%$ of its small-amplitude value up to $A\approx0.06$ (field) and $\delta\approx0.03$ (hopping), so the drives used in this paper are well beyond the perturbative range.

\begin{table}[tbp]
\caption{Numerical checks. Top: largest absolute deviations of $\mc G_{00}$ from direct inversion and of $T^{(0)}$ from ${\rm Tr}[\Gamma_SG^r\Gamma_DG^a]$ without drive, of Eq.~\eqref{eq:unitarity} from unity, and of the pole expansion from the LU solution, at $A=1$, $\delta=0.3$, $z=1$ (uniform ac flux) and $\omega=2$. Bottom: exponents of power-law fits for amplitudes below $0.03$ at $(\alpha,W)=(0.8,1)$; the expected values are $2$, except $4$ for $P_{\pm2}$.}
\label{tab:checks}
\centering\small\setlength{\tabcolsep}{2.5pt}
\begin{tabular}{lccc}
\toprule
& field & hopping & ac flux\\
\midrule
$\mc G_{00}$, no drive & \multicolumn{3}{c}{$1.2\times10^{-14}$}\\
$T^{(0)}$, no drive & \multicolumn{3}{c}{$1.1\times10^{-11}$}\\
unitarity & $1.2\times10^{-11}$ & $1.1\times10^{-11}$ & $9.7\times10^{-12}$\\
pole expansion vs LU & $4.0\times10^{-12}$ & $7.0\times10^{-12}$ & $6.3\times10^{-12}$\\
\midrule
$P_{\pm1}$ & $2.00$ & $2.00$ & --\\
$P_{\pm2}$ & $4.00$ & $3.96$ & --\\
$\max_E|T^{(0)}-T|$ & $2.00$ & $2.00$ & --\\
$I_{\rm inel}$ & $2.00$ & $1.98$ & --\\
\bottomrule
\end{tabular}
\end{table}

\textit{Low-rank solver.} With the wide-band self-energy the low-rank solver reproduces the pole expansion to $2\times10^{-16}$. For chain electrodes with $t_0=200$ the transmissions approach the wide-band ones to $0.3\%$. For $t_0=1$, $1.5$ and $3$, and for the reservoir-dot contact, the outgoing probabilities for each injection energy sum to one within $6\times10^{-13}$. For independent channels the static transmission agrees with ${\rm Tr}[\Gamma_SG^r\Gamma_DG^a]$ to $8\times10^{-13}$. A static ring between oscillating electrodes reproduces the Tien--Gordon formula to $1\times10^{-12}$, and a uniform oscillation of ring and electrodes reproduces the static transmission to $2\times10^{-12}$, which fixes the sign of the coherent injection.

\textit{Convergence.} We take $K=\max\{4,\lceil s_K/\omega\rceil+3,\lceil3/\omega\rceil+2\}$, where $s_K$ is $2A$ for the field and single-site drives, $4\delta$ for the hopping drive and $4z\omega$ for the ac flux (with $z'$ for the solenoid-like distribution). For the ac flux the harmonics of $H(t)$ are proportional to $J_m(z)$, which for $z\approx1$ falls below $3\times10^{-4}$ for $|m|\ge5$, so the resulting $K=7$--$8$ is conservative; increasing it by three changes $\Ib$ by $3\times10^{-10}$. In general, increasing $K$ by three changes the currents by less than $0.2\%$. The energy grid matters most for static currents carried by narrow resonances. At $(\alpha,W)=(0.5,1)$, $\phi_{\rm AAH}=0$, where the static current is $1.6\times10^{-3}$, refining the grid spacing from $10^{-3}$ to $6\times10^{-5}$ raises it by $4.5\%$, from $1.644\times10^{-3}$ to $1.720\times10^{-3}$, after which it is stable to $0.3\%$. Repeating the eight-phase ensemble with half the grid spacing changes the mean static current by $0.06\%$ and the field-drive gain by $0.1\%$, so the ensemble results are converged even where single small currents are not. At the two points of Fig.~\ref{fig:eres}, whose static currents of about $2\times10^{-3}$ come from narrow resonances, a five times finer grid changes the static and driven $\Ib$ by less than $0.2\%$.

\begin{figure}[tb]
\centering
\includegraphics[width=\columnwidth]{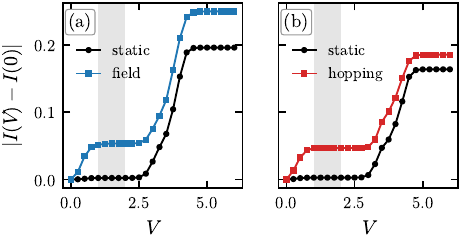}
\caption{$|I(V)-I(0)|$ up to $V=6$ at (a) $\alpha=0.8$, $W=1.23$ with the field drive ($A=1$) and (b) $\alpha=0.875$, $W=1.46$ with the hopping drive ($\delta=0.3$), $\phi_{\rm AAH}=0$, $\omega=2$. Black: static ring. Shading: bias range of $\Ib$.}
\label{fig:iv}
\end{figure}

\textit{Bias range.} In every configuration of the ensemble at moderate modulation, static or driven, $|I(V)-I(0)|$ is largest at $V=2$, so $\Ib$ is the current at $V=2$. Gains at smaller bias are somewhat larger: at $V=1$ they are $2.9$, $2.1$ and $2.9$ and at $V=1.5$ they are $3.0$, $2.7$ and $3.1$ for the field drive, the hopping drive and site $1$, against $2.5$, $2.0$ and $2.5$ at $V=2$. Figure~\ref{fig:iv} extends the bias to $V=6$ at the two points of Fig.~\ref{fig:eres}. At both points the static current reaches the driven $\Ib$ only at $V\approx3.5$, once the window extends to the bright states above $E\approx1$. Beyond that both currents saturate, at $0.20$ and $0.25$ (field drive point) and $0.16$ and $0.19$ (hopping drive point), so the large gains belong to the bias range $V\le2$, in which the window lies in the dark part of the spectrum.

\section{High-frequency limit}\label{app:hf}

For an onsite drive $\sum_nV_n\cos(\omega t)\,c_n^\dagger c_n$, the unitary transformation
\begin{equation}
U(t)=\exp\Big[i\sum_n\frac{V_n}{\omega}\sin(\omega t)\,c_n^\dagger c_n\Big]
\end{equation}
removes the time-dependent onsite terms and attaches a phase to each hopping,
\begin{equation}
t_{n,n+1}c_n^\dagger c_{n+1}\to t_{n,n+1}e^{i(V_n-V_{n+1})\sin(\omega t)/\omega}c_n^\dagger c_{n+1}.
\end{equation}
With $e^{iz\sin\omega t}=\sum_mJ_m(z)e^{im\omega t}$, the time average keeps only $m=0$ and renormalizes each bond as~\cite{Dunlap,Grifoni,Eckardt}
\begin{equation}
t_{n,n+1}\to t_{n,n+1}\,J_0\!\left(\frac{V_n-V_{n+1}}{\omega}\right).
\label{eq:J0}
\end{equation}
If a contact site has $V_p\neq0$, the same transformation dresses its coupling to the undriven electrode, which is the source of photon-assisted tunneling at the contacts. For the field drive the largest argument inside the ring is $2A\sin(\pi/N)/\omega\approx0.09$ at $A=1$, $\omega=2$, so $J_0\ge0.998$. The renormalization of the interior hoppings is negligible at every $\omega\ge2$, and at high frequency the field drive acts only through the contacts. For the ac flux every bond carries the phase directly, $t_{1,2}\to t_{1,2}J_0(z)$ on the modulated bonds. This leaves $\alpha$ unchanged and effectively increases $W$ relative to the bandwidth, as for high-frequency light on an AAH chain~\cite{Sarkar}. For the hopping drive the time average is the static Hamiltonian and, because $H_1=H_{-1}$, the first-order correction $\sum_{m\neq0}[H_m,H_{-m}]/(m\omega)$~\cite{Eckardt} vanishes, leaving corrections of order $\delta^2t_2/\omega^2$.

\begin{figure}[tb]
\centering
\includegraphics[width=\columnwidth]{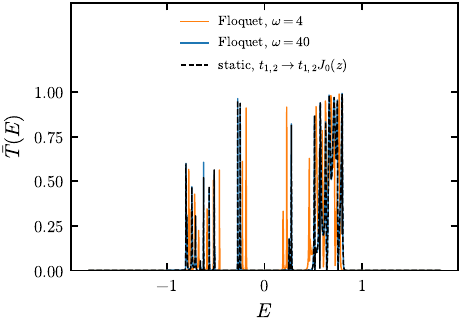}
\caption{High-frequency limit of the uniform ac flux ($z=1.5$, $\alpha=0.5$, $W=0.3$). As $\omega$ grows the Floquet transmission approaches that of the static ring with $t_{1,2}\to t_{1,2}J_0(z)$; at $\omega=4$ the deviations are still visible.}
\label{fig:hf}
\end{figure}

We checked these limits numerically. For the uniform ac flux the Floquet transmission approaches the renormalized static one (Fig.~\ref{fig:hf}), and so does the onsite drive in a geometry with both contact sites at zero potential. For the hopping drive ($\delta=0.3$, $\alpha=0.5$, $W=0.3$) the integrated deviation of $\Tbar(E)$ from the static transmission falls by a factor of $3.7$--$4.0$ each time $\omega$ doubles between $20$ and $80$, as expected for a $\delta^2t_2/\omega^2$ correction.

\section{Electrostatics and leads}\label{app:brackets}

The main results assume wide-band electrodes, a bias that drops entirely at the contacts and electrodes held at fixed potential against the field drive. Table~\ref{tab:brackets} relaxes each of these assumptions.

\begin{table}[!htb]
\caption{Electrostatics and leads (eight AAH phases, $\alpha<1$). Top: fraction $\eta$ of the bias dropping linearly along the ring, at $0.75\le W\le1.25$ with $\Ib$ taken over $V=1.5$ and $2$. Bottom: lead models at $0.5\le W\le1.5$; the reservoir-dot level is $\epsilon_d=0$ unless it follows the chemical potential of its electrode, $\epsilon_d=\mu_\ell$ (with $\Ib$ taken over $V=1$, $1.5$ and $2$). Last column: inelastic share of the field-drive current (\%) and its elastic part in units of the static current.}
\label{tab:brackets}
\centering\small\setlength{\tabcolsep}{2pt}
\begin{tabular}{lccccc}
\toprule
& $\langle\Ib\rangle$ & field & hop. & site $1$ & inel. / el.\\
\midrule
$\eta=0$ (contacts) & $0.0070$ & $2.49$ & $2.27$ & -- & --\\
$\eta=0.25$ & $0.0014$ & $6.06$ & $4.65$ & -- & --\\
$\eta=0.5$ & $0.0022$ & $3.12$ & $2.46$ & -- & --\\
$\eta=1$ & $0.0056$ & $1.48$ & $1.19$ & -- & --\\
\midrule
wide-band leads & $0.0087$ & $2.09$ & $1.89$ & $2.07$ & $63$ / $0.8$\\
chain leads, $t_0=2$ & $0.0085$ & $2.11$ & $1.91$ & -- & $62$ / $0.8$\\
chain leads, $t_0=1$ & $0.0082$ & $2.31$ & $1.82$ & -- & $50$ / $1.2$\\
reservoir dot, $\Gamma_d=0.25$ & $0.0016$ & $2.95$ & $1.54$ & $1.14$ & $12$ / $2.6$\\
reservoir dot, $\Gamma_d=0.5$ & $0.0034$ & $2.60$ & $1.59$ & $1.21$ & $24$ / $2.0$\\
reservoir dot, $\Gamma_d=1$ & $0.0054$ & $2.55$ & $1.75$ & $1.47$ & $41$ / $1.5$\\
dot, $\Gamma_d=0.5$, $\epsilon_d=\mu_\ell$ & $0.0013$ & $2.43$ & $1.54$ & -- & $75$ / $1.1$\\
\bottomrule
\end{tabular}
\end{table}

\textit{Bias drop.} We let a fraction $\eta$ of the bias drop linearly along each arm of the ring, $\epsilon_n\to\epsilon_n+\eta V(-\tfrac12+d_n/\tfrac N2)$, with $d_n$ the distance of site $n$ from the source along the ring. The rest drops at the contacts. A self-consistent profile lies between $\eta=0$ and $\eta=1$: weak tunnel coupling favors a drop at the contacts, but a strongly suppressed ring may carry much of it. Table~\ref{tab:brackets} gives $\eta=0$, $0.25$, $0.5$ and $1$. With a drop inside the ring the Hamiltonian depends on the bias, so every bias needs its own Floquet calculation. To keep the cost manageable we used the two largest biases, $V=1.5$ and $2$ (at $\eta=0$ the maximum is always at $V=2$; Appendix~\ref{app:checks}), and the three middle values $0.75\le W\le1.25$ of the moderate range. The static current depends non-monotonically on $\eta$. It is smallest at $\eta=0.25$, $0.0014$ against $0.0070$ at $\eta=0$ and $0.0056$ at $\eta=1$, and the gains are largest there, $4.7$ (hopping) and $6.1$ (field). A static scan in $\eta$ on the same points separates two effects. First, a small ramp already suppresses the current. At $V=2$ the phase-averaged static current falls from $0.0070$ to $0.0033$ at $\eta=0.05$ and to $0.0011$ at $\eta=0.25$, and its median falls by a factor of about ten. A potential difference $\eta V$ between the two ends of the ring of only $0.1$ is comparable to the widths of the resonances that carry the static current, and it detunes their source and drain ends. Second, at $V=2$ the current recovers for $\eta\ge0.5$, to $0.0043$ at $\eta=0.75$ and $0.0055$ at $\eta=1$, while at $V=1$ it keeps falling, to $0.0008$ at $\eta=1$. The recovery therefore needs a potential difference along the ring of order one, comparable to the gaps of the AAH spectrum, at which the ramp reorganizes the spectrum rather than detuning individual resonances. We have not analyzed this regime further. For a fully linear drop the field and hopping drives gain only $1.5$ and $1.2$. Because the ramp makes the Hamiltonian depend on the bias, the pumped current also changes with $V$, and in some driven configurations $I(V)-I(0)$ has the opposite sign to the static current. Their share rises with $\eta$: it is $15$--$24\%$ at $\eta=0.25$, $27$--$36\%$ at $\eta=0.5$ and $30$--$39\%$ at $\eta=1$, over both drives and $V=1.5$ and $2$. In this family $\Ib$ is therefore not purely bias driven, which is a further reason to read Table~\ref{tab:brackets} as a bracket. The field-drive gain thus lies between $1.5$ and $6.1$ across the family, and a quantitative prediction needs the self-consistent potential.

\textit{Electrodes following the field.} Whether metallic electrodes stay at fixed potential or partly follow the ac field depends on screening. With electrodes that oscillate as $\lambda U_\ell\cos\omega t$ (Sec.~\ref{sec:transmission}), the field-drive gain at moderate modulation falls from $2.09$ at $\lambda=0$ to $1.30$ at $\lambda=1$ ($1.76$, $1.52$ and $1.36$ for $\lambda=0.25$, $0.5$ and $0.75$). The field-drive result is therefore bracketed by these two values.

\textit{Leads.} Chain leads with $t_0=2$ and $t_0=1$, the latter with a band as narrow as that of the ring, give field-drive gains of $2.11$ and $2.31$, against $2.09$ for wide-band leads on the same phases. The narrow leads cut off sidebands outside their band. The inelastic share of the field-drive current then falls from $63\%$ to $50\%$, and the elastic current at the maximum rises from $0.8$ to $1.2$ times the static current, so part of the gain moves to the elastic channel through virtual sidebands. A narrow-band contact, in which the contact sites couple to a reservoir dot of width $\Gamma_d$, transmits only near the dot level, so electrons in the sidebands at $E\pm\omega$ cannot leave through it. We place the level at $\epsilon_d=0$, which treats the dot as part of the junction, fixed by a gate and not following the electrode. For $\Gamma_d=0.25$, $0.5$ and $1$ the static current falls to $0.0016$, $0.0034$ and $0.0054$. The field drive still gains $2.6$--$3.0$, but only $12$--$41\%$ of its current is inelastic, and its elastic part is $1.5$--$2.6$ times the static current. Here the gain is carried mostly by virtual sidebands, more so the narrower the dot. The other drives gain less, $1.5$--$1.8$ (hopping) and $1.1$--$1.5$ (site $1$). If instead the dot belongs to the electrode, its level follows the chemical potential, $\epsilon_d=\mu_\ell=\mp V/2$, and the Hamiltonian depends on the bias. For $\Gamma_d=0.5$ (with $V=1$, $1.5$ and $2$) the static current is $0.0013$, and the field and hopping drives gain $2.4$ and $1.5$, with an inelastic share of $75\%$ for the field drive. In this case, however, $I(V)-I(0)$ has the opposite sign to the static current in $21$--$41\%$ of the configurations. As the dot levels move with the bias, the pumped current changes as well, and $\Ib$ no longer isolates the bias-driven part. The narrow-band results therefore depend on how the dot is gated, and we give them only as a bracket.

\section{Ring size and lead coupling}\label{app:robust}

Table~\ref{tab:size} gives the gains at moderate modulation for other ring sizes and lead couplings, averaged over eight AAH phases. The sizes differ in how well the AAH potential closes around the ring. $Nb$ is $21.01$, $42.03$ and $89.00$ for $N=34$, $68$ and $144$, so these rings are close to rational approximants, while the others have a phase jump between sites $N$ and $1$ that acts as a local defect. An SSH ring needs $N$ even, and only every third Fibonacci number is even ($8$, $34$, $144$), so we also use the commensurate approximant $b_N={\rm round}(bN)/N$ for $N=10$, $12$, $24$ and $50$. With either choice the drives raise the phase-averaged current for every size, but the gain varies non-monotonically with $N$ and $b$ and follows the static current. The $144$-site ring, the next even Fibonacci size, carries $0.0042$ and gains $2.4$ (field) and $2.2$ (hopping), close to the values for $N=34$.

\begin{table}[!htb]
\caption{Ring size and lead coupling at moderate modulation ($\alpha<1$, $0.5\le W\le1.5$; eight AAH phases; $A=1$, $\delta=0.3$; shared lead mode unless stated). $b_N={\rm round}(bN)/N$: commensurate approximant. For $N=144$ the site-$1$ drive was not computed. Independent: independent channels at each contact site. Last column: inelastic share of the field-drive current (\%).}
\label{tab:size}
\centering\small\setlength{\tabcolsep}{3pt}
\begin{tabular}{lccccc}
\toprule
& $\langle\Ib\rangle$ & field & hop. & site $1$ & inel.\\
\midrule
$N=10$ & $0.0278$ & $1.67$ & $1.35$ & $1.40$ & $63$\\
$N=12$ & $0.0277$ & $1.51$ & $1.35$ & $1.18$ & $52$\\
$N=24$ & $0.0063$ & $2.84$ & $2.84$ & $2.95$ & $70$\\
$N=32$ & $0.0152$ & $1.43$ & $1.44$ & $1.47$ & $47$\\
$N=34$ & $0.0087$ & $2.09$ & $1.89$ & $2.07$ & $63$\\
$N=36$ & $0.0124$ & $1.49$ & $1.36$ & $1.56$ & $50$\\
$N=50$ & $0.0044$ & $2.69$ & $2.39$ & $3.05$ & $68$\\
$N=66$ & $0.0039$ & $2.48$ & $2.66$ & $3.11$ & $66$\\
$N=68$ & $0.0207$ & $1.29$ & $1.03$ & $1.04$ & $39$\\
$N=70$ & $0.0041$ & $2.33$ & $2.09$ & $2.59$ & $63$\\
$N=144$ & $0.0042$ & $2.41$ & $2.23$ & -- & $64$\\
\midrule
$N=10$, $b_N$ & $0.0293$ & $1.47$ & $1.33$ & $1.39$ & $60$\\
$N=12$, $b_N$ & $0.0113$ & $2.93$ & $2.27$ & $2.37$ & $69$\\
$N=24$, $b_N$ & $0.0050$ & $3.91$ & $2.96$ & $3.71$ & $70$\\
$N=50$, $b_N$ & $0.0083$ & $2.00$ & $1.89$ & $2.03$ & $59$\\
\midrule
$N=10$, independent & $0.0544$ & $1.39$ & $1.16$ & $1.19$ & $64$\\
$N=12$, independent & $0.0552$ & $1.21$ & $1.09$ & $1.06$ & $49$\\
\midrule
$\gamma=0.025$ & $0.0051$ & $2.16$ & $1.88$ & $2.01$ & $65$\\
$\gamma=0.1$ & $0.0140$ & $1.99$ & $1.92$ & $2.07$ & $61$\\
\bottomrule
\end{tabular}
\end{table}

Neighboring sizes show how strongly the static current, and with it the gain, depends on which resonances fall in the bias window. Around $N=34$ the rings with $32$ and $36$ sites conduct better ($0.015$ and $0.012$ against $0.0087$) and gain less ($1.4$--$1.6$ against $1.9$--$2.1$). Around $N=68$ the order is reversed: the $66$- and $70$-site rings carry $0.0039$ and $0.0041$ and gain $2.1$--$3.1$, while the $68$-site ring carries $0.021$ and gains only $1.0$--$1.3$. Splitting the points as in Table~\ref{tab:locext} shows where this comes from. At the points with localized window states the static current falls with size, from $0.0013$--$0.0021$ for $N=32$--$36$ to $0.0001$--$0.0004$ for $N=66$--$70$, as localization requires. At the points with extended window states it is $0.048$ for $N=68$, five times more than for $N=66$ and $70$ ($0.009$). The large current of the $68$-site ring is therefore a property of its extended window states, not a weaker filter: their bright fraction, $0.19$, is the same as for $N=34$. The size dependence of the gain is a finite-size resonance effect, and the gains at $N=34$ should not be extrapolated to other sizes.

Halving or doubling the lead coupling changes the static current to $0.0051$ and $0.0140$, roughly in proportion to $\gamma$, but leaves the gains between $1.6$ and $2.2$. In rings of $10$ and $12$ sites with independent channels the gains are $1.2$--$1.4$ ($N=10$) and $1.1$--$1.3$ ($N=12$), against $1.2$--$1.7$ and $1.2$--$1.5$ with the shared lead mode.

\section{ac flux}\label{app:flux}

A time-dependent flux $\Phi(t)=Nz\phi_0\sin(\omega t)/2\pi$ through the ring enters through Peierls phases on the ring bonds. On a graph with additional loops, the distribution of these phases is a physical choice of field and not a gauge choice. With rank-one contacts each lead site forms small loops with its contact sites, closed through the bonds $N$--$1$ and $1$--$2$ at the source and $N/2$--$N/2+1$ and $N/2+1$--$N/2+2$ at the drain. A flux confined to the interior of the ring, as from a thin solenoid, does not thread these loops. Our ac flux therefore puts no phase on these four bonds and spreads the total phase $Nz\sin\omega t$ evenly over the other $N-4$, that is, $z'=Nz/(N-4)\approx1.13z$ per bond. For comparison we also use the uniform distribution, $z\sin\omega t$ on every bond, which in addition threads each contact loop. For $N=34$ and $z=1$ the flux amplitude is about $5.4\,\phi_0$, far beyond an experimental ac Aharonov--Bohm flux, so we use this drive only as a theoretical reference. Its strength is $s=J_1(z')\sqrt{2(N-4)/N}\,\sqrt{(1+\alpha^2)/2}$, that is, $0.63$ at $\alpha=1$ and on average $19\%$ less for $\alpha<1$. With $J_1(z')=0.48$ per bond the drive is not a weak perturbation.

\begin{table}[tbp]
\caption{ac flux without loop threading ($z=1$, $\omega=2$; $\alpha<1$; $32$ phases or realizations). Columns: static $\langle\Ib\rangle$, gain with bootstrap interval, inelastic share (\%). Moderate: $0.5\le W\le1.5$ unless stated; strong: $W>1.5$; localized points as in Table~\ref{tab:locext}.}
\label{tab:flux}
\centering\small\setlength{\tabcolsep}{3pt}
\begin{tabular}{lccc}
\toprule
& static & gain & inel.\\
\midrule
shared lead mode, moderate & $0.0066$ & $2.04$ $[1.81,2.35]$ & $57$\\
shared lead mode, strong & $0.0016$ & $1.08$ $[0.68,1.89]$ & $83$\\
independent channels & $0.0219$ & $1.60$ $[1.41,1.82]$ & $60$\\
uncorrelated disorder & $0.0152$ & $1.31$ $[1.15,1.53]$ & $53$\\
shared, localized points & $0.0014$ & $4.63$ $[3.71,5.92]$ & $77$\\
independent, localized points & $0.0037$ & $3.55$ $[3.10,4.04]$ & $69$\\
\bottomrule
\end{tabular}
\end{table}

Table~\ref{tab:flux} collects the results. At moderate modulation the ac flux gains $2.0$, like the other global drives, but its gain depends less on the contact model: it falls to $1.6$ with independent channels and to $1.3$ with uncorrelated disorder of the same rms value. At matched static current (Sec.~\ref{sec:disorder}) it gains comparably with the AAH potential and with disorder, $1.9$--$4.4$ against $1.9$--$3.2$. At strong modulation its interval includes one. Its gain hardly changes with drive strength, from $1.8$ at $s=0.21$ to $1.6$--$1.7$ at $s=0.35$--$0.63$. A larger $z'$ raises the one-photon amplitude $J_1(z')$ on the $30$ interior bonds from $0.16$ to $0.48$, but it also reduces their static part to $J_0(z')$, from $0.97$ to $0.70$, and the inelastic share of the current falls from $62\%$ to about $50\%$, whereas for the field drive it rises from $42\%$ to $72\%$. The uniform distribution, which also threads the contact loops, gains $3.1$ at $z=1$ and $3.4$ at $z=34/30$ on eight phases, against $1.7$ for the solenoid-like flux on the same phases. Threading the contact loops thus modulates the interference within each contact. The pumped current of the ac flux at $\phi_{\rm AAH}=0$ reaches $0.08$.

\section{Optimal dimerization and topology}\label{app:optimum}

For $\phi_{\rm AAH}=0$ the hopping drive moves the optimal dimerization at moderate modulation, from $\alpha\approx1.75$ to $\alpha\approx0.6$ at $W=1$ (Appendix~\ref{app:single}). The shift is not tied to $\alpha(t)=(\alpha+\delta\cos\omega t)/(1-\delta\cos\omega t)$ crossing the gap-closing point. It appears already at $\delta=0.2$, where $\alpha(t)$ stays below $0.81$ for $\alpha\lesssim0.45$ and reaches $1$ only at $\alpha=0.6$. The decisive control is the in-phase modulation $t_{1,2}\to t_{1,2}(1+\eta\cos\omega t)$, which keeps $\alpha$ fixed and still puts the optimum at $\alpha\approx0.65$ with $\Ib=0.052$ against $0.034$ for the antiphase drive. In both cases $82$--$97\%$ of the current at the optimum is inelastic. The shift does not survive averaging over $\phi_{\rm AAH}$. Averaged over $32$ phases, the static optimum at $W=1$ already lies at $\alpha\approx0.65$, and the hopping drive leaves it there [Fig.~\ref{fig:phaseavg}(a),(c)]. The shift thus reflects where the resonances of one configuration lie relative to the bias window.

Topology does not enter. The ring has no edges, and for $W\neq0$ the AAH potential breaks the chiral symmetry that quantizes the SSH winding number. We computed two sets of invariants, which our conclusion is restricted to. For $N=34$, the Chern numbers on the torus of flux and AAH phase vanish for the central gap at every grid point where it is open ($718$ of $729$), for $\alpha<1$ and $\alpha>1$ alike, and the other open gaps have the same Chern numbers at $\alpha=0.5$ and $\alpha=1.48$. For the clean ring under the hopping drive at $\omega=2$, the Floquet winding numbers are $(\nu_0,\nu_\pi)=(-1,+1)$ on both sides of $\alpha=1$ wherever the gaps can be resolved~\cite{Asboth2014}. Neither distinguishes the dimerization regimes in which the optimum lies.

\section{Floquet states of the isolated ring}\label{app:floq}

\begin{figure*}[tbp]
\centering
\includegraphics[width=0.9\textwidth]{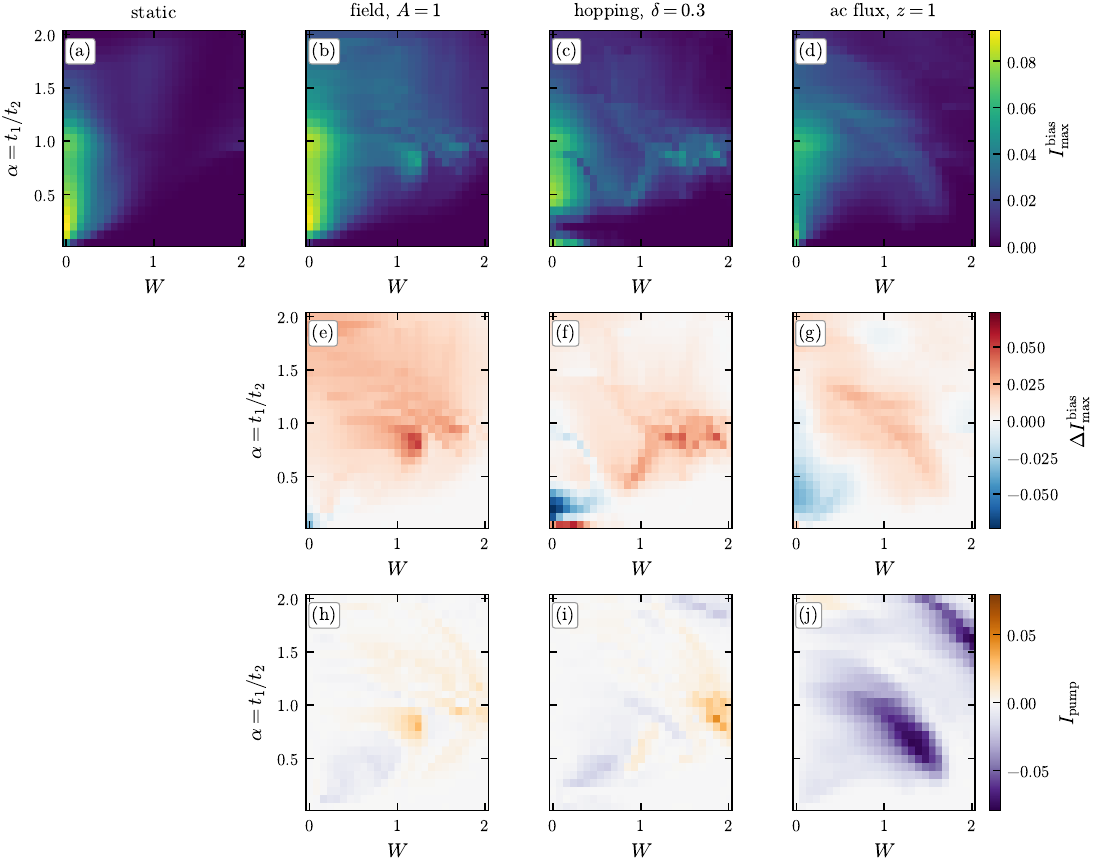}
\caption{Transport in the $(\alpha,W)$ plane for $\phi_{\rm AAH}=0$, $\omega=2$. Top row: $\Ib$ for the static ring (a), the field drive at $A=1$ (b), the hopping drive at $\delta=0.3$ (c) and the ac flux of Appendix~\ref{app:flux} at $z=1$ (d). Middle row (e)--(g): change of $\Ib$ relative to the static ring. Bottom row (h)--(j): pumped current $\Ip$.}
\label{fig:maps}
\end{figure*}

Whether the drive also delocalizes the states themselves is a property of the closed ring, and the system size matters. In an infinite system, a localized window state that the drive couples to an extended continuum at $E\pm\omega$ is not a Floquet eigenstate. As in the Fano--Anderson model it becomes a resonance of width $\Gamma=2\pi|V|^2\rho$. A finite ring shows this only when $\Gamma$ exceeds the level spacing at $E\pm\omega$. For the field and hopping drives the golden-rule rates of the window states, computed in a ring of $610$ sites, have medians of $0.003$--$0.009$ (Table~\ref{tab:floq}), $7$ to $50$ times smaller than the level spacing $\Delta_{34}$ of the $34$-site ring. The amplitude ratio that sets the mixing, $V/\Delta_{34}=\sqrt{\Gamma/2\pi\Delta_{34}}$, is $0.06$--$0.15$, and $\Gamma$ stays at or below $0.01$ when the Lorentzian width used for it is varied between $0.01$ and $0.04$. In the $34$-site ring the drive therefore hybridizes each window state with the few levels that lie near resonance. The IPR of the period-averaged Floquet densities shows this. At $(0.5,1)$ it falls from $0.22$ to $0.11$ (field) and $0.13$ (hopping). A two-level estimate with coupling $V=\sqrt{\Gamma\Delta_{34}/2\pi}$ to the nearest partner and a detuning distributed uniformly within $\Delta_{34}/2$ predicts IPRs of $0.14$, $0.30$ and $0.08$ at the first three points of Table~\ref{tab:floq}, close to the computed values. The densities are gauge invariant, and the field drive computed in its bond-phase gauge gives the same IPR. The field drive mixes more than the hopping drive although its bond phases are at most $0.09$. In the bond-phase gauge the hopping drive has $37$ times the total first-harmonic weight of the field drive, but most of it connects a state at $E$ to states near $-E$ and lies off resonance, and within $0.5$ of $E\pm\omega$ it has only half the weight of the field drive. A state that keeps weight $w$ on its localized core has an IPR close to $w^2$ times that of the core, so the IPR cannot exclude an extended tail. We therefore make no claim about the infinite system. On the scale of the ring, photon-assisted transmission in the open ring and drive-induced hybridization in the closed ring are two sides of the same coupling, and the open ring uses it without needing extended states at the window energy.

\begin{table}[!htb]
\caption{Floquet states of the isolated ring ($\omega=2$; $A=1$, $\delta=0.3$). Left: mean IPR of the period-averaged density of the Floquet states whose mean energy $\langle H_R^{(0)}\rangle$ lies in the bias window ($N=34$, $32$ AAH phases); ``static'' is for the eigenstates. The field drive computed in the gauge where it appears as bond phases gives the same IPR to within $10^{-5}$. Right: median golden-rule rate $\Gamma$ of the window states into states at $E\pm\omega$ for the field drive (in its bond-phase form, with the local strength of the $34$-site ring) and the hopping drive, computed in a ring of $610$ sites (four phases, Lorentzian width $0.02$), and the median level spacing $\Delta_{34}$ of the $34$-site ring at $E\pm\omega$. L/E: window states localized or extended in the static scaling analysis.}
\label{tab:floq}
\centering\footnotesize\setlength{\tabcolsep}{2.6pt}
\begin{tabular}{lcccccc}
\toprule
& \multicolumn{3}{c}{IPR, $N=34$} & \multicolumn{2}{c}{$\Gamma$, $N=610$} & \\
\cmidrule(lr){2-4}\cmidrule(lr){5-6}
$(\alpha,W)$ & static & field & hop. & field & hop. & $\Delta_{34}$\\
\midrule
$(0.5,1.0)$ L & $0.22$ & $0.11$ & $0.13$ & $0.0084$ & $0.0086$ & $0.059$\\
$(0.35,1.25)$ L & $0.38$ & $0.31$ & $0.28$ & $0.0030$ & $0.0055$ & $0.145$\\
$(0.8,1.25)$ E & $0.10$ & $0.07$ & $0.09$ & $0.0038$ & $0.0045$ & $0.128$\\
$(0.95,0.75)$ E & $0.05$ & $0.05$ & $0.05$ & -- & -- & --\\
\bottomrule
\end{tabular}
\end{table}
\section{Elastic and inelastic currents and pumping}\label{app:elinel}

\begin{figure*}[tbp]
\centering
\includegraphics[width=0.9\textwidth]{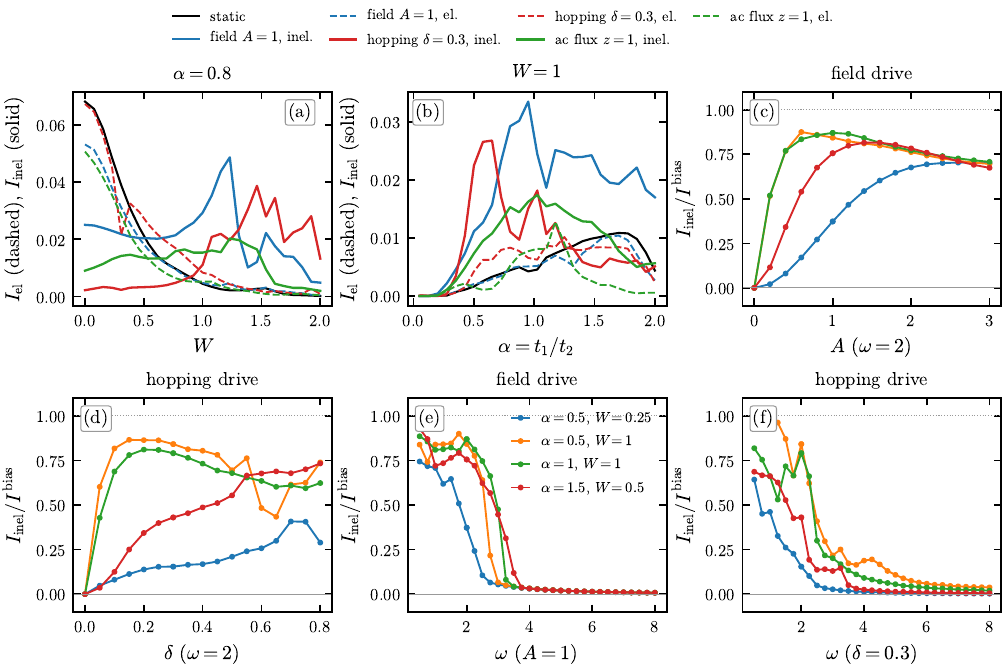}
\caption{Elastic and inelastic bias-driven currents ($\phi_{\rm AAH}=0$). (a) $I_{\rm el}$ (dashed) and $I_{\rm inel}$ (solid) against $W$ at $\alpha=0.8$, $\omega=2$, with the static current in black. (b) The same against $\alpha$ at $W=1$. (c)--(f) Inelastic share $I_{\rm inel}/\Ib$ at $(\alpha,W)=(0.5,0.25)$, $(0.5,1)$, $(1,1)$ and $(1.5,0.5)$, against (c) $A$ and (d) $\delta$ at $\omega=2$, and against $\omega$ for (e) the field drive at $A=1$ and (f) the hopping drive at $\delta=0.3$.}
\label{fig:elinel}
\end{figure*}

Along $\alpha=0.8$ the elastic currents follow the static one down as $W$ grows, and the inelastic current overtakes them at $W\approx0.46$ (field) and $0.97$ (hopping) [Fig.~\ref{fig:elinel}(a)]. The inelastic share rises with the drive amplitude, peaks at $A\approx0.6$--$1.6$ or $\delta\approx0.15$--$0.25$ at the points with $W\ge0.5$, and collapses above $\omega\approx3$ [Figs.~\ref{fig:elinel}(c)--(f)], where the gain itself disappears (Sec.~\ref{sec:freq}). These shares are for wide-band electrodes. With electrodes as narrow as the ring band, sidebands outside the electrode band cannot carry current, and part of the gain moves to the elastic channel through virtual sidebands (Appendix~\ref{app:brackets}).

At weak modulation and small $\alpha$ the hopping drive lowers the current. This is an elastic effect. At $\omega=2$ one photon connects the two SSH bands at $|E|=1$, in the middle of the bands $|t_2-t_1|\le|E|\le t_1+t_2$, and opens the Floquet gap at quasienergy $\omega/2$. For the clean chain at $\delta=0.3$ this gap is $0.35$ wide at $\alpha=0.2$, nearly the whole band width $2t_1=0.4$, but less than half the band width at $\alpha=0.5$. At $\alpha=0.2$, $W=0$ the current is $0.020$ at $\omega=2$ and $0.127$ at $\omega=2.2$, against a static $0.093$, and an in-phase modulation, which has no interband matrix elements in the clean ring, gives $0.093$.

The drives also pump a dc current at zero bias, of either sign and with maxima of about $0.03$ (field) and $0.04$ (hopping) at $\phi_{\rm AAH}=0$ (Appendix~\ref{app:single}). These are comparable to the bias-driven gain, which is why $\Ib$ subtracts $I(0)$. In the clean ring the pumped current vanishes ($|\Ip|<10^{-14}$). The reflection $n\to N/2+2-n$ maps the source sites $\{N,1,2\}$ onto the drain sites $\{N/2+2,N/2+1,N/2\}$ and $t_1$ bonds onto $t_1$ bonds. It leaves the hopping drive unchanged and reverses the field drive, which a half-period time shift undoes, so a dc current from source to drain must vanish~\cite{Moskalets,Kohler}. This is the generalized parity argument for laser-driven molecular wires~\cite{LehmannPRL,LehmannJCP}, applied to multisite contacts. The AAH potential breaks the reflection and allows pumping, and so does driving a single site: in the clean ring at $\alpha=0.5$, driving site $1$ pumps $+0.024$ and driving its mirror image, site $18$, pumps $-0.024$ [Fig.~\ref{fig:site}(g)].

\section{Single configuration}\label{app:single}

Figure~\ref{fig:maps} and Table~\ref{tab:single} give the results for the single configuration $\phi_{\rm AAH}=0$ on a $27\times27$ grid. The static maximum, $0.093$ at $\alpha\approx0.2$, $W=0$, agrees with Ref.~\cite{Sridhar}. Gains of a single configuration at strong modulation divide by static currents below $10^{-3}$ and depend on the grid, so the table gives only weak and moderate modulation. In this configuration the static ring conducts poorly for $\alpha<1$ at moderate modulation, and the hopping drive moves the optimum from the side $\alpha>1$ to $\alpha<1$ (Appendix~\ref{app:optimum}). After averaging over $\phi_{\rm AAH}$ the static optimum at $W=1$ already lies at $\alpha<1$ [Fig.~\ref{fig:phaseavg}(a)].

\begin{table}[!h]
\caption{Single configuration ($\phi_{\rm AAH}=0$, $27\times27$ grid, $\omega=2$; $A=1$, $\delta=0.3$). First row: static $\Ib$ averaged over $\alpha<1$. Gains are ratios of the driven to the static $\Ib$, both averaged over $\alpha<1$; inelastic shares are $\sum I_{\rm inel}/\sum\Ib$ over all $\alpha$. Sites $1$, $10$ and $18$ are driven alone. Strong modulation is omitted because the gains there divide by static currents below $10^{-3}$.}
\label{tab:single}
\centering\small\setlength{\tabcolsep}{4pt}
\begin{tabular}{lcccc}
\toprule
& \multicolumn{2}{c}{gain} & \multicolumn{2}{c}{inelastic share (\%)}\\
$W$ & $<0.5$ & $0.5$--$1.5$ & $<0.5$ & $0.5$--$1.5$\\
\midrule
static $\langle\Ib\rangle$ & $0.0454$ & $0.0044$ & -- & --\\
field & $1.13$ & $3.57$ & $47$ & $78$\\
hopping & $0.90$ & $3.34$ & $17$ & $58$\\
site $1$ & $1.33$ & $4.93$ & $52$ & $89$\\
site $10$ & $1.17$ & $2.05$ & $16$ & $51$\\
site $18$ & $0.91$ & $2.09$ & $34$ & $81$\\
Tien--Gordon & $1.15$ & $2.50$ & -- & --\\
\bottomrule
\end{tabular}
\end{table}

\end{document}